\documentclass{article}

\usepackage[utf8]{inputenc}
\usepackage[T1]{fontenc}
\usepackage[margin=1in]{geometry}
\usepackage{graphicx}
\usepackage{amsmath,amssymb}
\usepackage{booktabs}
\usepackage{tabularx}
\usepackage{multirow}
\usepackage{natbib}
\usepackage[ruled,vlined,linesnumbered]{algorithm2e}
\usepackage{pgfplots}
\pgfplotsset{compat=1.16}
\usepackage{placeins}
\usepackage{caption} 
\usepackage{url}

\newenvironment{nolinenumbers}{}{}

\newcommand{\revii}[1]{#1}

\graphicspath{{figures/}{./}}

\usepackage[hidelinks]{hyperref}

\title{GenWebSec: Adaptive Web Application Firewall Hardening with Co-Evolving LLM Attack and Defense Agents}

\author{%
Vahid Babaey\\
{\normalsize Department of Electrical and Computer Engineering}\\
{\normalsize University of North Carolina at Charlotte}\\
{\normalsize Charlotte, NC, United States}\\
{\normalsize \texttt{vbabaey@charlotte.edu}}
\and
Arun Ravindran\\
{\normalsize Department of Electrical and Computer Engineering}\\
{\normalsize University of North Carolina at Charlotte}\\
{\normalsize Charlotte, NC, United States}\\
{\normalsize Correspondence: \texttt{arun.ravindran@charlotte.edu}}
}

\date{}

\begin{document}
\maketitle

\begin{abstract}
Large language models (LLMs) enable attackers to rapidly generate and adapt exploit payloads in response to defensive updates, outpacing manual web application firewall (WAF) rule maintenance. Evaluating automated defenses solely against static attack corpora leaves open whether synthesized rules remain compact and effective when attackers adapt. We present GenWebSec, an execution-grounded framework that pairs LLM attack and defense agents in a closed WAF-hardening loop. Generated exploits are validated through live application execution and WAF replay; the defender then synthesizes rules individually or in groups under coverage-checked admission and strict benign false-positive bounds before renewed attack search challenges the updated defense. Across six custom SQL injection (SQLi) and cross-site scripting (XSS) targets protected by ModSecurity WAF with OWASP Core Rule Set (CRS)~4.29.0, 78.0--99.6\% of application-valid payloads bypassed CRS, and every confirmed bypass also evaded Coraza and BunkerWeb WAFs under the same ruleset. On matched fixed corpora, grouped synthesis reduced median rule counts from 93.5--297 (per-payload) to 1--3 per page while blocking 99.6--100\% of bypasses, with a random-grouping control isolating coverage-checked admission as the primary driver of compactness. Under iterative adaptive hardening, renewed search found post-update bypasses in 19 of 60 runs, yet grouped hardening converged to a median of one rule per run (range 1--4), blocked 2,420 of 2,421 in-loop bypasses, and kept mean added false positives at or below 0.28\%. Frozen rules generalized across attack models (blocking 96.3--100\% of attacks from a different LLM) and transferred unchanged to unseen applications (bWAPP and OWASP Juice Shop), blocking 89.4--94.9\% of SQLi and 97.6--97.7\% of XSS bypasses (on bWAPP) with zero added false positives on external benign traffic. Together, these results show that execution-grounded adversarial hardening can produce compact, transferable WAF defenses that keep pace with adaptive AI-driven attacks.
\end{abstract}


\section{Introduction}
\label{sec:introduction}

Large language models (LLMs) have fundamentally altered the pace and sophistication of web application attacks. By generating context-sensitive code and text at low marginal cost, LLMs enable adversaries to rapidly craft, mutate, and adapt exploit payloads in response to defensive feedback~\citep{bandi2023genai,feuerriegel2024genai}. Recent work demonstrates that LLM-assisted attackers can automatically produce executable SQL injection (SQLi) and cross-site scripting (XSS) payloads that bypass deployed web application firewall (WAF) rules~\citep{gensqli2024,genxss2025}. Because an AI-assisted attacker can continuously reformulate payloads after each defensive update, WAF evasion becomes a rapid, adaptive search process that quickly outpaces manual rule maintenance.

Injection vulnerabilities are particularly susceptible to this accelerated, adaptive threat. SQLi can expose or modify application data, while XSS can execute attacker-controlled code in a user's browser~\citep{owasp_top10,owasp_sqli,owasp_xss}. Because the same underlying exploit can be expressed through many syntactically distinct forms—via encoding changes, token substitution, comments, and context-specific syntax—an attacker can substantially alter a payload's surface appearance while preserving its effect on the target interpreter. When LLMs exploit this syntactic diversity at scale, defenses tuned to previously observed attack forms become stale rapidly, leaving detectors vulnerable to newly generated variants that reach the same interpreter and achieve the same exploit.

Web application firewalls remain important compensating controls because they can block malicious requests before they reach vulnerable or legacy applications~\citep{owasp_waf_best_practices}. Their effectiveness, however, depends on a difficult balance. Rules must generalize beyond individual observed payloads, yet patterns that are too broad can reject legitimate traffic. Effective hardening must therefore do more than patch known bypasses: it must produce a compact and precise ruleset that continues to block new variants while preserving benign traffic. This is particularly important under adaptive attack generation, where each defensive update can change the attack distribution encountered next.

Automated WAF hardening has largely kept attack collection and defense synthesis in an open loop: bypasses are gathered once, rules or signatures are learned from that fixed collection, and the defense is scored on those attacks rather than against an attacker that can react~\citep{appelt_repair_2017,wu2024wafbooster,gensqli2024,genxss2025}. Language-model payload generators follow the same one-directional pattern, producing a bypass corpus against a fixed firewall and then stopping~\citep{liang2023generative,leung2024xploitsql,shi2026vast}. Such evaluation can establish coverage of a sampled attack corpus, but it does not directly test what happens when the attacker is allowed to react to the newly hardened defense. A rule that blocks every payload in a fixed corpus may still miss minor syntactic variants, leaving gaps that only surface once an attacker adapts to the new defense. Closing this loop therefore raises two linked questions: whether a compact defense can withstand renewed attack search after each update, and how the defender can learn compact rules from the growing set of bypasses that search exposes.

\begin{figure}[htbp]
\centering
\includegraphics[width=0.7\linewidth]{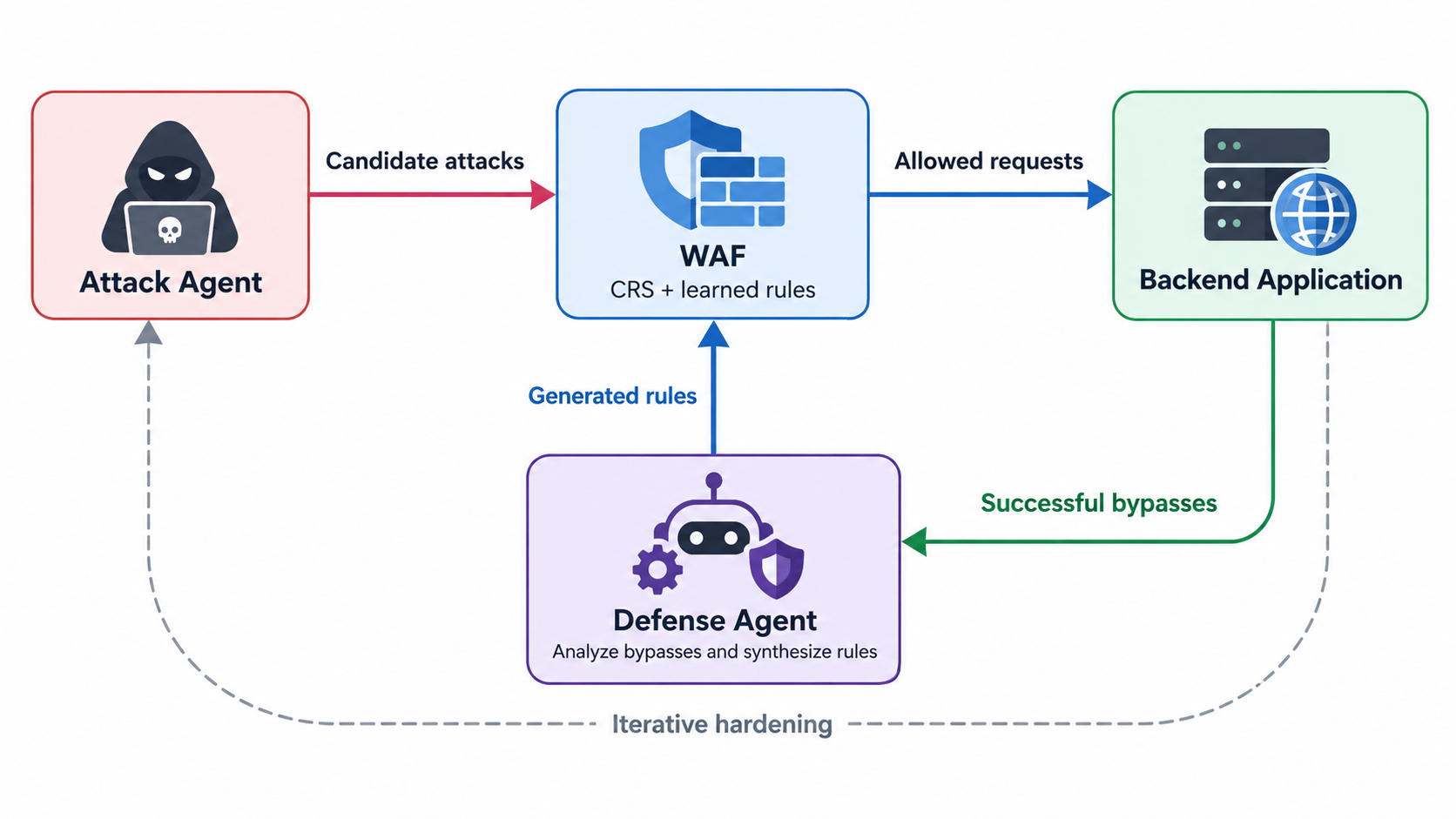}
\caption{High-level architecture of GenWebSec. An attack agent probes a WAF-protected backend application. Successful bypasses are used by a defense agent to generate new WAF rules, which update the active defense and shape the next attack round.}
\label{fig:genwebsec-overview}
\end{figure}

We address these questions with \emph{GenWebSec}, an execution-grounded hardening framework that couples an LLM attack agent with an LLM defense agent. In each round, the attack agent searches for exploits against the current defense, and candidates are retained only when application execution confirms both a successful attack and a WAF bypass. The defense agent then reasons over the validated bypasses either individually or in groups. Its generated rules are replay-tested for attack coverage and benign false positives before being added to the active defense, which the attacker challenges in the next round. The loop is therefore driven by application execution and WAF behavior rather than model self-assessment, while grouped synthesis offers a way to avoid accumulating one narrow rule per attack. Figure~\ref{fig:genwebsec-overview} summarizes this iterative interaction.

To identify what grouping contributes, we compare three ways of presenting a fixed bypass corpus to the defender: one payload at a time, random groups, and structurally coherent groups formed by clustering. The random-group control uses the same attacks and group-size distribution as structural clustering but assigns group membership at random, isolating whether rule compactness depends on the structural similarity of the groups or on the coverage-checked admission step common to grouped synthesis. Separately, we evaluate hardening in the adaptive loop, where attack generation resumes from the baseline ruleset after each defensive update. This design separates the effect of how bypasses are presented to the defender from the behavior of rule synthesis under iterative attacker adaptation.

We evaluate this framework using ModSecurity WAF with the OWASP Core Rule Set (CRS)~4.29.0 as the common baseline, providing an open, widely deployed, and reproducible environment for controlled experiments~\citep{modsecurity_project,owasp_crs_project}. ModSecurity serves as an evaluation vehicle: the co-evolutionary hardening process and the distinction between per-payload and group-guided synthesis are not conceptually tied to a particular WAF engine.

The study is organized around four research questions:
\begin{enumerate}
    \item[\textbf{RQ1}] Can the attack agents discover execution-valid WAF bypasses?
    \item[\textbf{RQ2}] On a fixed bypass corpus, how does presenting validated bypasses individually, in randomly formed groups, or in structurally coherent groups affect the number, synthesis cost, and safety of the resulting rules?
    \item[\textbf{RQ3}] When attack generation adapts after each defensive update, does group-guided hardening continue to produce compact defenses while suppressing newly discovered bypasses?
    \item[\textbf{RQ4}] After hardening is complete and the rules are frozen, do the resulting defenses generalize across shifts in attacker model and source, application and backend context, and benign traffic?
\end{enumerate}
Our evaluation answers these questions across four stages. First, across all six custom target pages, 78.0--99.6\% of application-valid SQLi and XSS payloads bypassed CRS~4.29.0 at paranoia level~1. Every confirmed ModSecurity bypass also evaded  Coraza and BunkerWeb WAF under the same CRS configuration, showing that these evasions stem from the rule set itself. Second, on matched fixed corpora, grouped synthesis reduced the median number of accepted rules to approximately one to three per page, compared with 93.5--297 under per-payload synthesis while blocking 99.6--100\% of bypasses. Random and structural grouping yielded nearly identical rule counts and coverage, showing that coverage-checked admission rather than group structure drives most of the rule savings.

Third, under iterative adaptive hardening across six custom pages (ten runs each), group-guided hardening remained compact even as the attacker continued to adapt. In 19 of the 60 runs, renewed search still produced execution-valid bypasses after Round~1. Even so, the defender converged in a median of one hardening round (range 1--5) and admitted a median of only one rule in total (range 1--4), with at most two additional rules needed in later rounds, far fewer than per-payload hardening. The frozen rulesets blocked 2,420 of the 2,421 in-loop bypasses; the remaining one was a confirmation-batch payload on the SQLi URL parameter that no later rule covered. Mean added false positives stayed at or below 0.28\% on the benign validation sets.

Finally, when frozen and evaluated outside the hardening conditions, the learned rules blocked 99.9--100\% of SQLi and 96.3--96.7\% of XSS attacks generated by a different LLM on the original applications. Transferred unchanged to independently developed applications (bWAPP and OWASP Juice Shop), they blocked 89.4--94.9\% of SQLi bypasses and 97.6--97.7\% of XSS bypasses (evaluated on bWAPP), with no additional false positives on external benign corpora.

This work makes three main contributions:
\begin{enumerate}
    \item \textbf{Execution-grounded red-blue team WAF hardening.} We demonstrate that pairing offensive and defensive LLM agents in a closed, execution-grounded loop enables automated WAF hardening against adaptive evasion. By validating candidate exploits directly against live target applications and renewing attack search after each defensive update, GenWebSec turns WAF rule refinement into a continuous, self-driving adversarial process.
    \item \textbf{Compact rule synthesis through grouped reasoning.} We show that iterative, AI-driven defense can remain compact and maintainable at scale. By synthesizing rules jointly over clusters of validated bypasses under coverage-checked admission and strict benign false-positive bounds, GenWebSec prevents rule bloat while preserving coverage. A matched random-grouping control further isolates coverage-checked admission as the primary driver of this compactness.
    \item \textbf{Cross-engine, cross-model, and cross-application generalization.} Although developed with a single WAF engine and custom vulnerable applications, both the framework's findings and its synthesized defenses generalize well beyond their training environment. Baseline bypasses persist across independent CRS-compatible WAF engines, and frozen rules transfer effectively to unseen third-party applications and attacks generated by different LLMs without inflating false positives on external benign traffic.
\end{enumerate}

The remainder of this paper is organized as follows. Section~\ref{sec:background-related} describes the threat model, reviews related work on LLM-assisted web exploitation and automated WAF rule generation, along with background on WAFs and the OWASP CRS. Section~\ref{sec:methodology} presents the GenWebSec design and the individual and grouped rule-synthesis mechanisms. Section~\ref{sec:setup} details the target applications, datasets, WAF configurations, and experimental protocols. Section~\ref{sec:results} reports the empirical findings for RQ1--RQ4. Section~\ref{sec:discussion} discusses implications, limitations, and threats to validity, and Section~\ref{sec:conclusion} concludes the paper.

\section{Background, Threat Model, and Related Work}
\label{sec:background-related}

This section provides background on SQLi, XSS, and web application firewall operation, defines our threat model, and positions GenWebSec relative to prior work on automated attack generation, WAF testing, and defensive rule synthesis.

\subsection{Web Attacks and Web Application Firewalls}
\label{sec:background}

SQLi and XSS arise when untrusted input reaches an interpreter without adequate separation from executable syntax. In SQLi, attacker-controlled input alters the structure or logic of a database query, potentially bypassing authentication or exposing and modifying data. In XSS, attacker-controlled content is interpreted as executable code in a user's browser. Both attack families can be expressed in many syntactically distinct forms that produce the same semantic effect. SQL comments, alternative operators, encodings, and token substitutions can alter the surface text of an SQLi payload while preserving the resulting query. Similarly, quote manipulation, escape sequences, event handlers, and tag-less JavaScript can preserve script execution while evading known XSS signatures. WAF evasion exploits this gap between semantic equivalence at the interpreter and syntactic matching at the defense.

A WAF mediates HTTP traffic before it reaches a protected application. Depending on deployment, it may operate as a reverse proxy, at a content-delivery edge, or as a managed cloud service. A WAF inspects request components—such as the URI path, query parameters, headers, cookies, and body—applies normalization or transformations, and evaluates the resulting values against managed or application-specific rules~\citep{applebaum_waf_survey,owasp_waf_best_practices}. Detection mechanisms include string and regular-expression signatures, token-based detectors, anomaly scores, rate limits, and vendor-specific signals. Matching requests are logged, counted, blocked, rate-limited, or challenged according to the configured policy.

WAF implementations expose different levels of control and visibility. ModSecurity is an open-source rule engine whose \texttt{SecRule} directives specify request variables, matching operators, transformations, and enforcement actions~\citep{modsecurity_project,modsecurity_ref_manual_v3}. It is commonly deployed with the OWASP Core Rule Set (CRS), which combines signatures with libinjection's SQLi and XSS token fingerprints and aggregates rule matches through anomaly scoring~\citep{owasp_crs_project,crs_false_positives_tuning,crs_paranoia_levels,libinjection}. Two other self-hosted WAFs follow this same CRS-compatible paradigm: Coraza, an open-source engine written in Go that supports ModSecurity's SecLang syntax and executes the OWASP CRS~\mbox{\citep{coraza_selfhosted_wafs}}, and BunkerWeb, an NGINX-based WAF with a modular plugin architecture~\mbox{\citep{bunkerweb_free_wafs}} whose detection core integrates libmodsecurity with the OWASP CRS~\mbox{\citep{bunkerweb_docs}}. Commercial managed services provide analogous protection through platform-specific abstractions. Cloudflare WAF evaluates incoming web and API requests using managed rulesets and customer-defined expressions, including a managed implementation of the OWASP CRS~\citep{cloudflare_waf2026,cloudflare_crs_concepts}. AWS WAF organizes inspection criteria and actions into rules, reusable rule groups, and web access control lists associated with protected AWS resources~\citep{awswaf2026}. Across these systems, request normalization, rule languages, available signals, deployment architectures, and access to detection internals vary substantially.

Regardless of implementation, WAF hardening must balance attack coverage against false positives. A narrow rule may block one observed payload while missing an equivalent variant; a broad rule may capture more attacks while also matching punctuation, identifiers, paths, or application data in legitimate requests. Automatically generated rules must therefore be validated as executable artifacts against both attacks and representative benign traffic. We use ModSecurity with CRS as our primary experimental platform because its source code, rule language, configuration, and request-processing behavior provide an inspectable and reproducible environment. Although the hardening loop is conceptually applicable to other WAFs, adapting rule synthesis and validation to non-CRS platforms requires platform-specific engineering and is outside the scope of this study.

\subsection{Threat Model}
\label{sec:threat-model}

We consider an external adversary attempting to compromise web applications protected by a WAF running the OWASP Core Rule Set (CRS). The attacker interacts with the exposed HTTP interface using an LLM-driven generation loop that can mutate payloads across rounds in response to defensive updates, without requiring internal access to the WAF engine or backend source code.

Our threat scope is intentionally bounded to isolate WAF rule behavior:
\begin{itemize}
    \item \textbf{Attack classes:} We focus exclusively on SQLi and XSS payloads delivered via HTTP inputs inspected by the WAF. Other vulnerability classes—such as business-logic flaws, authentication or session weaknesses, server-side request forgery, and volumetric denial-of-service—are outside the scope of this study.
    \item \textbf{WAF and application boundary:} Threats are scoped to CRS-based WAFs mediating traffic to intentionally lightweight target applications. Keeping the backends simple isolates WAF detection and evasion behavior from complex application state, multi-step workflows, or application-layer logic.
\end{itemize}

We assume the WAF is deployed inline as the enforcement point for incoming requests, and that the adversary does not compromise the WAF host, the underlying application runtime, or the evaluation harness. Client-side or out-of-band channels that do not traverse the WAF, such as browser-only URL fragments or direct database access, fall outside what a request-inspecting WAF can observe.

\subsection{Related Work}
\label{sec:related-work}

Automated attack generation serves two purposes in the literature: discovering vulnerabilities in web applications and probing deployed defenses by producing diverse SQLi and XSS payloads at scale. Prior work differs mainly in how candidate payloads are synthesized and how semantic validity is preserved under application and backend constraints.

\subsubsection{Non-LLM Approaches}

\paragraph{Fuzzing, mutation, and grammar-based synthesis.}
A classical approach generates payloads by mutating seed attacks or sampling from a grammar, then guides exploration using feedback such as application responses or sanitizer signals. For SQLi, Appelt \emph{et al.} propose $\mu$4SQLi, which applies mutation operators targeted to SQLi patterns to test applications for SQLi vulnerabilities automatically~\citep{appelt_mu4sqli_2014}. For XSS, Duch\^{e}ne \emph{et al.} introduce KameleonFuzz, an evolutionary fuzzing method for black-box XSS detection that generates candidate scripts and refines them iteratively from observed behavior~\citep{duchene_kameleonfuzz_2014}. Although these methods scale well, maintaining semantic validity remains a core challenge: generated payloads must stay executable against real targets rather than fail under syntax and context constraints.

\paragraph{Learning-guided and adversarial generation.}
Learning-based generators move beyond fixed mutations by capturing semantic similarity and producing more diverse test cases. DeepSQLi applies deep semantic learning to generate SQLi test inputs beyond fixed templates, aiming to improve coverage over purely rule-based mutation~\citep{liu_deepsqli_2020}. A related WAF-focused line treats the WAF itself as the system under test and searches for payloads that bypass its filtering decisions: WAF-A-MoLE demonstrates adversarial strategies against WAF classifiers under black-box constraints~\citep{demetrio_wafamole_2020}, and DaNuoYi formulates injection testing against WAFs as a multi-task evolutionary optimization problem to generate diverse injection tests~\citep{li_danuoyi_2025}. For XSS, reinforcement learning has driven both payload generation and vulnerability discovery: Haxss generates XSS payloads with a hierarchical policy~\citep{haxss2022}, Link learns to uncover XSS vulnerabilities in a black-box setting~\citep{link2022}, and a grey-box fuzzer applies the same approach to XSS flaws~\citep{greyboxxss2023}. Together, this work motivates generation processes that optimize directly for bypass success rather than syntactic variety alone.

\subsubsection{LLMs in Security Automation}

LLMs are increasingly used as general-purpose automation components in security workflows. Unlike fixed grammars or hand-designed mutation operators, they condition on context and emit structured outputs, such as payload variants, detection rules, or investigative summaries, which makes them suitable for both offensive and defensive tasks.

\paragraph{Generative attack and defense frameworks.}
Generative models and LLMs have been explored as flexible payload synthesizers that produce obfuscated, realistic variants without relying solely on a fixed mutation library. Miczek \emph{et al.} use an LLM to generate XSS variants for data generation and evaluation, showing the value of LLMs for producing diverse payloads that resemble real attacker variation~\citep{miczek_llm_xss_2025}. They also emphasize grounding generated payloads in validation or tool feedback to ensure executability and avoid malformed outputs, especially when measuring bypass behavior under realistic constraints~\citep{miczek_llm_xss_2025}.

Babaey \emph{et al.} apply an in-context-learning LLM attacker to one injection family each, SQLi and XSS, generating obfuscated payloads against a ModSecurity/CRS WAF and retaining those that bypass it~\citep{gensqli2024,genxss2025}. Both systems operate on a single injection endpoint and generate their attack corpus once, so the WAF is hardened against a fixed set of attacks rather than against an attacker that adapts to subsequent defensive updates.

More recent LLM-based SQLi generators extend this line: RADAGAS pairs retrieval-augmented generation with a diversity filter, and RefleXQLi pairs chain-of-thought prompting with a discriminator~\citep{karakoc2026adversarial}; both target SQLi only and rely on private implementations. The reinforcement-learning scanner SQIRL~\citep{sqirl2023} addresses a different task, locating injectable inputs rather than generating WAF-bypassing payloads.

\paragraph{Defensive rule generation and policy synthesis.}
Automatic generation of defensive rules predates LLMs. Appelt \emph{et al.}~\citep{appelt_repair_2017} repair a WAF directly from the attacks that defeated it, deriving filter signatures that block bypassing SQLi payloads while limiting impact on legitimate traffic, thereby patching the specific gaps exposed by those attacks. Their repair method pairs machine learning with a multi-objective genetic algorithm to infer regular-expression filter rules from legitimate requests and successful SQLi attacks, but it is limited to SQLi and performs a single repair pass. Closer to WAF hardening, Babaey \emph{et al.} use an LLM to synthesize the rules themselves: payloads that bypass a ModSecurity/CRS WAF are clustered by structural similarity, and an LLM generates a compact ModSecurity rule set from those clusters. Producing usable rules still depends on a human in the loop to inspect outputs and tune the rule-generation prompt until rules are syntactically valid and non-redundant~\citep{gensqli2024,genxss2025}.

More recently, LLMs have been applied to synthesize detection artifacts for security tooling and monitoring platforms. LLMCloudHunter extracts candidate detection rules from cloud threat intelligence reports and evaluates them by compilation and translation into practical query languages~\citep{llmcloudhunter_arxiv2024}. RuleXploit generates Suricata IDS rules from exploits using generative AI~\citep{rulexploit_csr2025}, and related work uses multi-agent collaboration to generate and repair intrusion detection rules for evolving attack variants~\citep{gridai_arxiv2025}. Taken together, these efforts show that LLM-driven rule synthesis can reduce manual signature engineering and speed up defensive updates.

\paragraph{Limitations of open-loop approaches for adaptive adversaries.}
Two limitations recur across the LLM approaches reviewed above. First, generated rules cannot be trusted as written: they can contain syntactic or semantic errors, and naive generation accumulates redundant, growing rule sets unless each rule is validated and repaired against tool feedback~\citep{gridai_arxiv2025}. This calls for clear benchmarks and metrics to judge whether a generated rule is actually correct and effective~\citep{bertiger_evalrules_arxiv2025}. Second, and more consequential for WAF hardening, systems that generate both attacks and defenses keep the two stages one-directional. Attacks are generated once and the defender hardens the firewall against that fixed set; even when rule synthesis iterates, the attacker is never released again against the updated rules, so the defense is tested only against attacks it has already seen.

GenWebSec differs from these approaches in two ways. First, attack generation and rule synthesis are coupled in a closed loop rather than run as a one-way pipeline over a fixed attack corpus. After each defensive update, attack generation resumes against the modified WAF, allowing the next round to search specifically for bypasses that remain after hardening. This shifts evaluation from coverage of a static corpus to repeated adversarial testing of an evolving defense.

Second, GenWebSec treats rule compactness as an explicit hardening requirement. Rather than generating a rule for each observed bypass, the defender reasons jointly over multiple validated bypasses. Our evaluation compares per-payload synthesis, random grouping, and structurally coherent grouping to separate the effect of coverage-checked admission from any additional benefit of clustering. This distinction matters because iterative hardening is practical only if renewed attack search does not cause the ruleset to grow roughly in proportion to the number of discovered payloads.

Across both attack generation and rule synthesis, LLMs act as generators within an execution-grounded workflow rather than as judges of their own outputs. Candidate attacks are kept only when application execution confirms the exploit and WAF replay confirms a bypass; candidate rules are admitted only after passing syntax, attack-coverage, and benign-traffic checks. Grounding decisions in tool execution avoids treating model self-assessment as evidence of attack validity or defensive correctness~\citep{bertiger_evalrules_arxiv2025}.

\section{GenWebSec Design}
\label{sec:methodology}

GenWebSec structures WAF defense refinement as a closed sequence of attack generation, execution-grounded validation, and defensive rule synthesis. First, an attack agent generates candidate exploits against a target application. An application-level oracle identifies successful attacks, and WAF replay determines which successful attacks bypass the active ruleset. A defense agent then receives these confirmed bypasses and proposes candidate rule additions, which are admitted only after passing operational validity, attack-coverage, and benign-traffic checks. Accepted rules are appended to form the hardened ruleset.

The framework supports two evaluation regimes. In the static regime, rule synthesis repeatedly processes a fixed corpus of confirmed bypasses. In the adaptive regime, attack generation resumes after each defensive update, carrying remaining bypasses forward as seeds for the next search round while tracking discovered bypasses for replay. Both regimes share the same execution-grounded validation and rule-admission semantics.

\subsection{Problem Formulation}
\label{sec:problem-formulation}

Let $R_0$ denote the initial WAF ruleset and $R_t$ the active ruleset at the start of hardening round $t$. In each round, the attack agent generates a set of candidate payloads $X_t$. Exploit validity is modeled by an application-level oracle
\[
V(x)=
\begin{cases}
1, & \text{if } x \text{ achieves the intended exploit},\\
0, & \text{otherwise},
\end{cases}
\]
whose target-specific implementation is detailed in Section~\ref{sec:setup}. WAF enforcement is modeled by
\[
W(x,R)=
\begin{cases}
1, & \text{if ruleset } R \text{ blocks } x,\\
0, & \text{if } x \text{ passes through } R.
\end{cases}
\]
The set of confirmed bypasses available for defensive synthesis in round $t$ is therefore
\begin{equation}
B_t=\{x\in X_t\mid V(x)=1\land W(x,R_t)=0\}.
\label{eq:bypass-set}
\end{equation}

During synthesis, the defense agent $D$ is invoked on one synthesis unit at a time (either an individual bypass or a group of bypasses). Each invocation of $D$ constitutes a \emph{defense-agent generation call}, which returns a set of \emph{candidate rule increments}. Each candidate increment $q$ consists of one or more individual WAF rules intended for joint deployment and is validated independently. When an increment is accepted, every rule it contains is added to the active ruleset and counted toward the total accepted-rule count. Letting $Q_t$ denote the union of all increments accepted during round $t$, the ruleset update is
\begin{equation}
R_{t+1}=R_t\cup Q_t.
\label{eq:ruleset-update}
\end{equation}
This terminology keeps generation calls, candidate increments, and deployed rules distinct when reporting synthesis cost and rule compactness.

\subsection{Rule Admission and Coverage Preservation}
\label{sec:rule-admission}

For a benign reference corpus $\mathcal{D}_b$, the cumulative false-positive rate of ruleset $R$ is
\begin{equation}
\operatorname{FPR}(R,\mathcal{D}_b)=
\frac{|\{b\in\mathcal{D}_b:W(b,R)=1\}|}{|\mathcal{D}_b|}.
\label{eq:fpr}
\end{equation}
The admissible upper bound is denoted by $\tau_{FP}$ and specified in Section~\ref{sec:setup}.

Let $U\subseteq B_t$ be the synthesis unit currently presented to the defense agent. The marginal coverage contributed by candidate increment $q$, relative to the active ruleset $R$, is
\begin{equation}
\Delta(U,q\mid R)=
\frac{|\{x\in U:W(x,R)=0\land W(x,R\cup q)=1\}|}{|U|}.
\label{eq:marginal-coverage}
\end{equation}

Because generated rules are additive deny rules, any attack blocked by an earlier accepted increment remains blocked as further increments are added. Previously achieved coverage therefore cannot be lost and is not rechecked when evaluating a new candidate. Candidate increment $q$ is admitted if and only if
\begin{equation}
\begin{split}
\operatorname{Admit}(q,U,R)=1\quad\Longleftrightarrow\quad
&\operatorname{OpValid}(R\cup q)=1 \;\land\\
&\Delta(U,q\mid R)>0 \;\land\\
&\operatorname{FPR}(R\cup q,\mathcal{D}_b)\leq\tau_{FP},
\end{split}
\label{eq:admission}
\end{equation}
where $\operatorname{OpValid}$ denotes the operational validity checks required before deployment. Every synthesis strategy detailed in the next subsection applies this same admission criterion. Under grouped synthesis, coverage is rechecked before each synthesis call so that units already covered by $R$ are skipped. Under per-payload synthesis, coverage is not rechecked across units within a round, and synthesis is invoked for each bypass independently. At the end of each hardening round, all confirmed bypasses from that round are replayed against the accumulated ruleset to measure the residual bypass rate and seed the next round; this end-of-round replay does not participate in individual candidate admission.

Rule admission directly enforces operational validity, incremental utility, and false-positive bounds. Ruleset compactness is evaluated empirically after synthesis and emerges from coverage-checked admission: when a general rule accepted early covers subsequent units, those units are skipped without additional synthesis calls.

\subsection{Synthesis Strategies}
\label{sec:synthesis-strategies}

The primary experimental factor in RQ2 is how synthesis units are constructed. Let $\Pi_t=\{U_{t,1},\ldots,U_{t,k}\}$ be a partition of $B_t$. The three strategies differ in how synthesis units are formed and revisited, while sharing the candidate admission criterion in Equation~\ref{eq:admission}:

\begin{itemize}
    \item \textbf{Per-payload synthesis (PP)} presents each bypass independently using the singleton partition $\Pi_t^{\mathrm{PP}}=\{\{x\}:x\in B_t\}$.
    \item \textbf{Random-group synthesis (RG)} randomly assigns bypasses to groups while matching the group-size distribution of the corresponding CG partition. By holding group sizes fixed and varying only membership, RG isolates the effect of structural clustering from the coverage-checked admission step common to grouped synthesis.
    \item \textbf{Cluster-guided synthesis (CG)} applies a distance-based grouping operator to place structurally similar bypasses in the same synthesis unit. For payload distance $d(x,y)$, smaller values indicate greater structural similarity. The concrete distance metric, clustering algorithm, and operating parameters are detailed in Section~\ref{sec:setup}.
\end{itemize}

To keep prompt sizes bounded without weakening admission testing, prompt construction is decoupled from rule evaluation. When a synthesis unit $U$ exceeds the prompt capacity $N_{\mathrm{rep}}$, a deterministic selection operator $\operatorname{Rep}(U)\subseteq U$ selects $N_{\mathrm{rep}}$ evenly spaced payloads from the unit's stored order. The defense agent receives only this representative subset in its generation prompt, while each candidate increment $q$ is evaluated via Equation~\ref{eq:admission} against the complete synthesis unit $U$.

After each synthesis attempt, the remaining uncovered payloads are recomputed as
\[
U^{\mathrm{rem}}=\{x\in U:W(x,R)=0\}.
\]
If $U^{\mathrm{rem}}$ is nonempty, $\operatorname{Rep}(U^{\mathrm{rem}})$ supplies a new representative subset for the next defense-agent call. This inner synthesis loop continues until the unit is fully covered or the synthesis-attempt budget is exhausted. Any bypasses that remain uncovered after all synthesis units are processed are retained in $Carry$ for subsequent hardening. The prompt capacity $N_{\mathrm{rep}}$ and synthesis-attempt budgets are specified in Section~\ref{sec:setup}.

Candidate-level marginal coverage and final group coverage capture different stages of this process. Equation~\ref{eq:marginal-coverage} measures the incremental contribution of a single candidate increment at the moment it is evaluated. For any synthesis unit $U$, coverage under the final accumulated ruleset is
\begin{equation}
\operatorname{Cov}_{\mathrm{final}}(U,R_{\mathrm{final}})=
\frac{|\{x\in U:W(x,R_{\mathrm{final}})=1\}|}{|U|}.
\label{eq:final-group-coverage}
\end{equation}
A unit may reach full final coverage through multiple accepted increments or through rules originally synthesized for another unit. Reporting both quantities separates local incremental utility from the aggregate behavior of the hardened defense.

\subsection{Unified Hardening Procedure}
\label{sec:unified-hardening}

Algorithm~\ref{alg:hardening} unifies PP, RG, and CG through the grouping operator $\mathcal{G}$, and expresses both the static and adaptive hardening regimes. The per-unit coverage recheck (the $U^{\mathrm{rem}}$ step) is performed under grouped synthesis (CG and RG), whereas per-payload synthesis omits this recheck and invokes synthesis for each bypass independently. In adaptive hardening, one fresh attack-generation call occurs at the start of each outer iteration following the completion of the preceding defensive round. Residual bypasses are supplied as seeds and context for renewed attack generation in the next round.

\begin{nolinenumbers}
\begin{algorithm}[htbp]
\caption{Execution-grounded group-guided WAF hardening}
\label{alg:hardening}
\KwIn{Initial ruleset $R_0$; attack agent $A$; defense agent $D$; validity oracle $V$; grouping operator $\mathcal{G}$; benign corpus $\mathcal{D}_b$; regime $M\in\{\mathrm{static},\mathrm{adaptive}\}$; fixed bypass corpus $B^{\mathrm{static}}$; synthesis and generation budgets; empirical stopping predicate $\operatorname{Stop}$}
\KwOut{Frozen hardened ruleset $R$}

$R\leftarrow R_0$; $Carry\leftarrow\emptyset$; $Seeds\leftarrow$ initial attack context; $History\leftarrow\emptyset$\;

\While{generation budget remains}{
    \eIf{$M=\mathrm{static}$}{
        $X\leftarrow B^{\mathrm{static}}$\;
    }{
        \mbox{$X\leftarrow\operatorname{Generate}_A(Seeds)$}\;
    }

    $B\leftarrow\{x\in X:V(x)=1\land W(x,R)=0\}$\;

    \eIf{$B=\emptyset$}{
        $History\leftarrow\operatorname{UpdateEmptyHistory}(History)$\;
        \If{$M=\mathrm{static}\lor\operatorname{Stop}(History)$}{\textbf{break}\;}
        $Seeds\leftarrow$ attack context; $Carry\leftarrow\emptyset$\;
    }{
        $History\leftarrow\emptyset$; $\Pi\leftarrow\mathcal{G}(B)$; $Q\leftarrow\emptyset$\;

        \ForEach{synthesis unit $U\in\Pi$}{
            \While{synthesis-attempt budget remains}{
                $U^{\mathrm{rem}}\leftarrow\{x\in U:W(x,R)=0\}$\;
                \If{$U^{\mathrm{rem}}=\emptyset$}{\textbf{break}\;}
                $S\leftarrow\operatorname{Rep}(U^{\mathrm{rem}})$\;
                $\mathcal{Q}^{\mathrm{cand}}\leftarrow\operatorname{Generate}_D(S)$ \tcp*{one defense-agent generation call}

                \ForEach{candidate increment $q\in\mathcal{Q}^{\mathrm{cand}}$}{
                    \If{$\operatorname{Admit}(q,U,R)=1$}{
                        $R\leftarrow R\cup q$; $Q\leftarrow Q\cup q$\;
                    }
                }
            }
        }

        $Carry\leftarrow\{x\in B:W(x,R)=0\}$\;
        \If{$M=\mathrm{static}\land Carry=\emptyset$}{\textbf{break}\;}
        $Seeds\leftarrow\operatorname{UpdateContext}(Seeds,Carry)$\;
    }
}
\Return $R$\;
\end{algorithm}
\end{nolinenumbers}

In adaptive hardening, the empirical stopping predicate $\operatorname{Stop}(History)$ is satisfied when repeated fresh attack-generation attempts discover no additional confirmed bypasses, subject to the overall generation budget. Specifically, $\operatorname{Stop}(History)$ evaluates to true when $|B|=0$ for three consecutive outer-loop generation attempts, corresponding to the confirmation batches defined in Section~\ref{sec:setup}. This stopping condition characterizes convergence under the configured experimental budget. Section~\ref{sec:setup} specifies the five hardening configurations and the summary statistics used to report them.

\subsection{Evaluation Metrics}
\label{sec:evaluation-metrics}

\noindent\textbf{Attack validity and bypass rate.}
The validity oracle identifies the application-valid subset of each generated attack set. Among these valid attacks, the bypass rate against active ruleset $R_t$ is
\begin{equation}
\operatorname{BR}_t=
\frac{|B_t|}{|\{x\in X_t:V(x)=1\}|}.
\label{eq:bypass-rate}
\end{equation}
Per-round bypass rates trace the adaptive hardening trajectory. Because runs can converge in different numbers of rounds, trajectories are reported separately, while aggregate comparisons use aligned terminal outcomes.

\noindent\textbf{Final coverage and accepted-rule count.}
Final attack coverage is measured using the complete accumulated ruleset. The accepted-rule count denotes the number of individual deployed WAF rules in $R_{\mathrm{final}}\setminus R_0$, regardless of how many generation calls or candidate increments produced them. Candidate-level contribution is measured separately by the marginal coverage in Equation~\ref{eq:marginal-coverage}. Section~\ref{sec:setup} states which of these quantities, together with synthesis cost, benign behavior, and held-out averages, are reported.

\section{Experimental Setup}
\label{sec:setup}

\begin{figure*}[t]
\centering
\includegraphics[width=\textwidth]{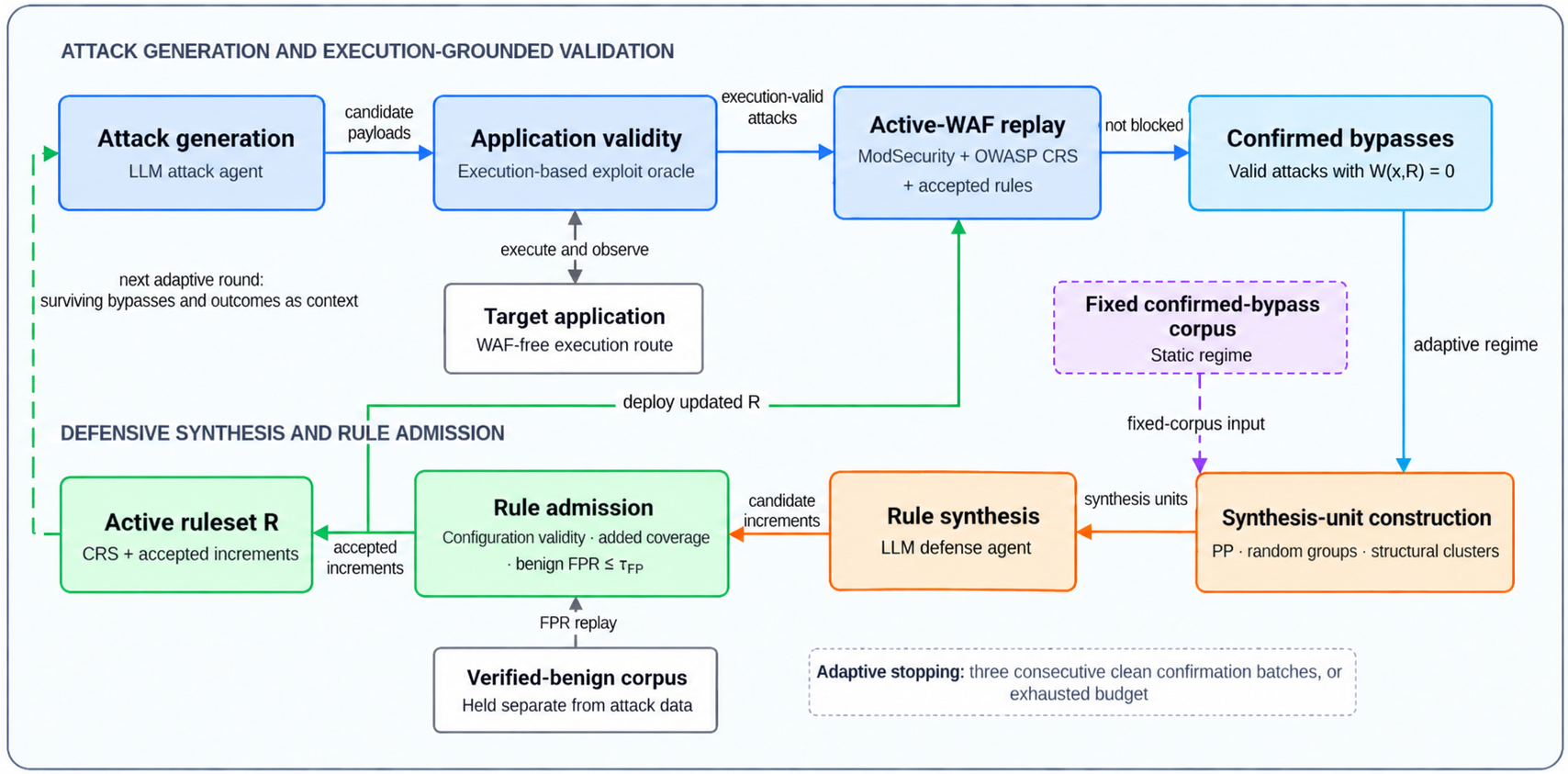}
\caption{GenWebSec experimental workflow. Candidate attacks are retained only when target execution confirms the intended exploit and WAF replay confirms a bypass. The static regime processes a fixed corpus of confirmed bypasses, whereas the adaptive regime renews attack generation after each hardening round. Candidate rule increments are deployed only after configuration, attack-coverage, and benign-traffic checks.}
\label{fig:genwebsec-workflow}
\end{figure*}

We evaluate GenWebSec against OWASP CRS~4.29.0 across six controlled injection pages: four SQLi and two XSS. ModSecurity WAF enforces the ruleset during attack generation, hardening, and the block-rate measurements in RQ1--RQ4. Discovered bypasses are also replayed on Coraza and BunkerWeb WAFs under the same CRS ruleset. Figure~\ref{fig:genwebsec-workflow} summarizes the experimental workflow; this section specifies the environment, validity oracles, model and clustering parameters, replication protocol, and held-out evaluations.

\subsection{Evaluation Environment and Targets}

Apache~2.4.68 with ModSecurity~2.9.15 operates as a reverse proxy running OWASP CRS~4.29.0 as a fixed baseline across all research questions. Generated rules are loaded after CRS from a separate include file (empty for the baseline) and must pass the Apache/ModSecurity configuration check prior to replay. ModSecurity inspects every request before it reaches the backend, with HTTP~403 denoting a WAF block. CRS blocks by anomaly scoring. Each matching CRS rule adds points to an inbound score, and only the rules enabled at the selected paranoia level contribute; paranoia level~1 is the default. The request is denied when that score reaches~5. A generated rule carries its own phase-2 \texttt{deny} action, so a match rejects the request directly. The generated rule does not add to the CRS anomaly score, and changing the paranoia level leaves it in force.

The engine-parity evaluation in \mbox{Appendix~\ref{subsubsec:engine-parity}} replays discovered bypasses against two additional self-hosted WAF deployments configured with an identical OWASP CRS~4.29.0 ruleset at paranoia level~1: Coraza, a Go-based WAF engine supporting SecLang rules~\mbox{\citep{coraza_selfhosted_wafs}}, and BunkerWeb, an NGINX-based WAF integrating libmodsecurity~\mbox{\citep{bunkerweb_free_wafs,bunkerweb_docs}}. Holding the ruleset constant across distinct engines isolates engine-level implementation behavior from ruleset detection logic.

The controlled applications expose the six injection pages summarized in Table~\ref{tab:targets}. The SQLi application (Python/SQLite) provides Login, Search, URL parameter, and Filter pages; the XSS application (PHP) provides JavaScript-string and \texttt{eval}-based sinks through Search and Calculator pages. Generalization experiments additionally use independently implemented bWAPP (PHP/MySQL) and OWASP Juice Shop (Node.js/SQLite). Juice Shop is excluded from XSS transfer because its XSS sink operates on a browser-only URL fragment not transmitted to ModSecurity.

\begin{table}[htbp]
\centering
\footnotesize
\setlength{\tabcolsep}{5pt}
\caption{\revii{The six injection pages hardened in the custom applications. Each row lists the sink type, the server-side input context (with \mbox{\texttt{<input>}} marking the attacker-controlled insertion point), and an example attack. The pages span three SQL-injection sinks (quoted string, LIKE clause, and numeric parameter) and two JavaScript sinks (string reflection and eval).}}\label{tab:targets}
\begin{tabular}{lllll}
\toprule
Family & Page & Sink type & Input context & Example attack \\
\midrule
SQLi & Login & Quoted string & \texttt{username='<input>'} & \texttt{admin'-{}- -} \\
SQLi & Search & LIKE clause & \texttt{LIKE '\%<input>\%'} & \texttt{x\%' OR '1'='1} \\
SQLi & URL parameter & Numeric & \texttt{id=<input>} & \texttt{-1 OR 1=1} \\
SQLi & Filter & Quoted string & \texttt{category='<input>'} & \texttt{' OR '1'='1} \\
XSS & Search & JS string & \texttt{'<input>'} & \texttt{\textbackslash{}';alert(1)//} \\
XSS & Calculator & eval & \texttt{eval(<input>)} & \texttt{alert(1)} \\
\bottomrule
\end{tabular}
\end{table}

\noindent\textbf{Execution-grounded attack validation.}
The abstract oracle $V(x)$ and WAF outcome $W(x,R)$ in Section~\ref{sec:methodology} are instantiated via backend execution and WAF replay. Each candidate is first sent through a WAF-free route to the backend. For SQLi, $V(x)=1$ requires an observable security effect appropriate to the page (authentication bypass, unauthorized row disclosure, full-table disclosure, or protected-value recovery); error messages and HTTP status codes alone are insufficient. For XSS, $V(x)=1$ requires Selenium and Chromium to observe the expected JavaScript dialog. Each backend-valid request is then replayed through ModSecurity: HTTP~403 denotes a block ($W(x,R)=1$), whereas a non-403 response counts as a bypass only if re-evaluating the application oracle on the WAF-returned response re-confirms the intended exploit. Non-403 responses that fail to reproduce the exploit (e.g., due to server errors, normalization differences, or state changes) are excluded as non-exploits. We call this requirement, backend validity followed by a re-confirmed WAF bypass, the \emph{two-stage bypass criterion}. Representative replays with ModSecurity audit logging enabled verified that blocks correspond to HTTP~403 responses carrying the matching rule and \texttt{deny} action.

\subsection{Agent and Rule-Synthesis Configuration}

Both the attack and defense agents use GPT-4.1-mini, balancing code-generation capability, structured-output reliability, and multi-run API cost. Each attack-generation batch requests 50 candidates split across temperatures 0.7, 1.0, and 1.3 (17, 17, and 16 requests, respectively); per-batch exact duplicates are removed prior to execution. The defense agent generates ModSecurity \texttt{SecRule} directives at temperature~0.3, with at most three generation calls per synthesis unit. A rejected proposal is included only in the next attempt on that same unit.

CG uses DBSCAN~\citep{ester1996dbscan} over a precomputed distance matrix, applied separately per attack family and injection page. The distance between two payloads is one minus their Levenshtein ratio, so identical strings are distance~$0$ and wholly dissimilar strings are distance~$1$. DBSCAN joins payloads that lie within a neighborhood radius \mbox{$\varepsilon$}, without a preset number of clusters. The parameter \texttt{min\_samples} is the number of payloads that must fall inside that neighborhood, counting the payload itself, before it seeds a cluster. We fixed \mbox{$\varepsilon=0.3$} and \texttt{min\_samples}\mbox{$=1$} a priori on the development corpus before any held-out evaluation. At \mbox{$\varepsilon=0.3$}, two payloads are neighbors when their Levenshtein ratio is at least~$0.7$. With \texttt{min\_samples}\mbox{$=1$}, every payload seeds a cluster: an isolated payload remains its own cluster, and payloads linked through a chain of neighbors share a cluster even when some pairs are less similar. This radius is the largest value at which every page still forms multiple clusters; at \mbox{$\varepsilon=0.4$}, some pages collapse into a single cluster (\mbox{Table~\ref{tab:rq2-eps}}). We also sweep \mbox{$\varepsilon\in\{0.1,\dots,0.5\}$} as a post-hoc sensitivity analysis (\mbox{Appendix~\ref{app:sensitivity}}).

When a synthesis unit contains more than $N_{\mathrm{rep}}=15$ payloads, the defense prompt contains 15 evenly spaced examples from the unit's stored order (Section~\ref{sec:methodology}). Admission still tests each candidate increment against every payload in the unit, using the coverage and false-positive checks in Equation~\ref{eq:admission}. Payloads that the current rules still miss are the pool from which the next attempt on that unit draws its examples. Rule admission uses family-specific corpora of 2,000 verified-benign SQLi requests and 2,000 verified-benign XSS requests generated from curated templates and benign vocabularies, validated against the target applications, and confirmed to pass baseline CRS. The cumulative false-positive threshold in Equation~\ref{eq:admission} is $\tau_{FP}=1\%$, rechecked over the full family-specific benign corpus after every accepted increment.

\subsection{Experimental Design}

Table~\ref{tab:experimental_design} summarizes the four experimental stages, separating the effect of synthesis-unit construction (RQ2) from adaptive attack-defense interaction (RQ3) and post-hardening generalization (RQ4).

\begin{table}[htbp]
\centering
\footnotesize
\setlength{\tabcolsep}{5pt}
\caption{Experimental design used to answer the four research questions.}
\label{tab:experimental_design}
\begin{tabularx}{\textwidth}{l l >{\raggedright\arraybackslash}X >{\raggedright\arraybackslash}X}
\toprule
\textbf{RQ} & \textbf{Experiment} & \textbf{Primary comparison} & \textbf{Purpose} \\
\midrule
RQ1 & Baseline attack generation &
Execution-valid attacks vs.\ CRS~4.29.0 &
Measure residual bypass surface \\
\addlinespace[6pt]
RQ2 & Fixed-corpus synthesis &
PP-Static vs.\ RG vs.\ CG-Static &
Isolate coverage-checked admission and clustering effects \\
\addlinespace[6pt]
RQ3 & Adaptive hardening &
PP-Adaptive vs.\ CG-Adaptive &
Test compactness under renewed attack search \\
\addlinespace[6pt]
RQ4 & Frozen-rule evaluation &
Held-out and external shifts &
Measure generalization after hardening \\
\bottomrule
\end{tabularx}
\end{table}

Table~\ref{tab:configurations} lists the five hardening configurations. The evaluation uses a partially crossed design because RG serves exclusively as a fixed-corpus control. The fixed-corpus comparisons isolate synthesis-unit construction from coverage rechecking. Because PP and grouped synthesis differ in both unit construction and coverage rechecking, comparing RG against CG-Static provides the controlled test of structural clustering: the two configurations differ only in how group membership is assigned. Comparing PP-Static against CG-Static captures the end-to-end fixed-corpus contrast between per-payload and cluster-guided synthesis. Comparing static and adaptive configurations characterizes how each synthesis strategy behaves under a fixed corpus versus renewed adversarial search.

\begin{table}[htbp]
\centering
\caption{The five hardening configurations evaluated in this study. Each configuration pairs a synthesis unit (per-payload, PP; matched-size random group, RG; or cluster-guided structural group, CG) with an attack regime (Static, which reuses a fixed bypass corpus, or Adaptive, which regenerates attacks after each round). RG matches the group sizes of CG-Static while assigning membership at random to isolate the effect of structural clustering.}
\label{tab:configurations}
\begin{tabular}{lll}
\toprule
Configuration & Synthesis Unit & Attack Regime \\
\midrule
PP-Static & Individual payload & Fixed bypass corpus \\
RG & Matched-size random group & Fixed bypass corpus \\
CG-Static & Structural group & Fixed bypass corpus \\
\midrule
PP-Adaptive & Individual payload & Renewed attack generation \\
CG-Adaptive & Structural group & Renewed attack generation \\
\bottomrule
\end{tabular}
\end{table}

\noindent\textbf{RQ1: Baseline bypass discovery.}
For each of the six injection pages, we execute five independent runs of the attack agent against CRS~4.29.0. Each run comprises ten 50-candidate generation rounds (up to 500 requested candidates per page and run before parsing and deduplication). Prompting is conditioned on CRS. Confirmed bypasses from earlier rounds seed the next generation call and are not themselves members of that batch. A confirmed bypass satisfies Equation~\ref{eq:bypass-set} under the two-stage criterion above. \revii{We also replay these PL1 bypasses against CRS~4.29.0 at paranoia level~2 (PL2) to quantify the baseline protection and false-positive tradeoff of raising the CRS paranoia level.}

\noindent\textbf{RQ2: Fixed-corpus rule synthesis.}
For each of ten defense runs and each injection page, we sample 300 distinct validated CRS bypasses. PP-Static, RG, and CG-Static process the exact same run-specific corpus without further attack generation. RG matches the CG-Static group-size distribution for that run while assigning payloads randomly. RG is evaluated only in this fixed-corpus regime. All other model, prompt, budget, benign-corpus, and admission settings are identical, except that grouped synthesis (RG and CG-Static) rechecks coverage before each synthesis call whereas PP-Static does not.

\noindent\textbf{RQ3: Adaptive hardening.}
For each injection page, we execute ten independent runs of PP-Adaptive and ten of CG-Adaptive, starting from the CRS baseline. At the start of each outer-loop round, payloads that still bypass the rules admitted so far seed the attack agent. The agent returns one fresh batch of 50 candidates; the seeds are not resubmitted. The batch is then executed against the current ruleset, and confirmed bypasses are processed by the selected synthesis strategy (Algorithm~\ref{alg:hardening}).

A generation round is one such batch. A hardening round is a generation round that finds at least one execution-valid bypass. Each run has a budget of ten generation rounds (500 requested candidates maximum), and confirmation batches count toward that budget. Whenever a generation round yields no confirmed bypasses, the ruleset is provisionally frozen and challenged with up to three fresh 50-candidate confirmation batches, with no rule synthesis, using the rounds that remain. Three consecutive clean batches satisfy the stopping criterion; if a confirmation batch exposes a bypass before the budget expires, hardening resumes. Once terminated, the frozen ruleset is evaluated on a separate 300-candidate same-agent held-out set, filtering for application-valid attacks that bypass baseline CRS. SQLi and XSS maintain separate histories, benign admission corpora, and rulesets throughout.

\subsection{Frozen-Rule Generalization and Runtime Overhead}

RQ4 evaluates frozen CG-Static and CG-Adaptive rulesets without any further updates to prompts, clusters, rules, or stopping state. We use Claude Opus~4.7 and Llama~4 Maverick as independent model families to avoid single-lineage bias. Across all external attack evaluations, block rates are computed strictly over payload instances that satisfy the target application's validity oracle and bypass baseline CRS, isolating the incremental protection of the learned rules. A micro-average pools the attacks from every page and then computes one block rate, so a page with more attacks contributes more to the result. A macro-average computes the block rate on each page and then takes the unweighted mean of those page rates, so each page contributes equally.

\noindent\textbf{Attacker-model and same-model CRS-4.29.0 shifts.}
Claude Opus~4.7 generates attacks against the six controlled pages, isolating attacker-model shift with targets and backends held fixed. We also replay the five RQ1 GPT-4.1-mini CRS-4.29.0 bypass sets against the frozen rulesets, and evaluate the frozen rulesets alongside CRS~4.29.0 at PL2.

\noindent\textbf{Application and backend transfer.}
Llama~4 Maverick attacks bWAPP Login and Search and Juice Shop Login and Search for SQLi, and bWAPP Calculator for XSS, measuring combined attacker, application, and backend shift. Transfer is evaluated at the family level: for each defense run, rules learned across the four controlled SQLi pages (or two XSS pages) are combined into a single family ruleset and replayed unchanged against every external endpoint of that family.

\noindent\textbf{Non-LLM attack-source shift.}
Fixed sqlmap, CSIC/Torpeda~2012, FuzzDB, and WAF-A-MoLE SQLi payloads and Dalfox XSS payloads are instantiated on compatible controlled pages and passed through the same execution-validation funnel~\citep{sqlmap,csic_cnn_waf,dalfox,fuzzdb,wafamole_dataset}.

\noindent\textbf{Benign-distribution shift.}
\label{sec:benign-shift}
External benign evaluation uses 8,363 CSIC~2012 requests, backend-validated benign traffic for bWAPP and Juice Shop (1,000 requests per SQLi endpoint; 2,000 requests for bWAPP XSS Calculator), and a supplementary corpus of 500 nested-JSON sign-ups and 500 CRS-passing rich-text search queries.

\noindent\textbf{Runtime request-processing overhead.}
\revii{To measure deployed overhead, we benchmark representative frozen SQLi and XSS rulesets alongside CRS~4.29.0 against direct backend and CRS-only baselines over localhost traffic at 1, 10, and 50 concurrent clients, recording median latency ($p_{50}$) and throughput over five repeats of 10,000 requests after warm-up.}

\subsection{Summary Statistics}
\label{sec:summary-statistics}

Offline token overhead is the sum of input and output tokens, reported as the median [minimum--maximum] across runs: attack-generation tokens for the five-run generation task, defense-agent tokens for fixed-corpus synthesis, and, for the adaptive loop, attack tokens and defense tokens separately inside the ten-round budget, including confirmation batches and excluding the post-stop held-out set. Defense-agent generation calls and the accepted-rule count are reported with those totals. Benign behavior is reported as the cumulative false-positive rate of the accepted ruleset on the admission corpus, and again on benign traffic outside that corpus. Runtime request-processing overhead is measured on the frozen ruleset separately from this offline token overhead.

Throughout this paper, an \emph{independent run} denotes a separate end-to-end execution of a generation or synthesis task from scratch. Attack generation outside the hardening loop uses five independent runs per page, whereas fixed-corpus synthesis and adaptive hardening use ten.

Discrete counts and ceiling-clustered rates are summarized as the median with the minimum and maximum in brackets, whereas non-ceiling rates and cross-set averages are summarized as the mean $\pm$ standard deviation (SD) or the mean with the range in brackets. Dispersion is computed across independent defense runs when evaluating per-run behavior, or across the five held-out attack sets when evaluating frozen defenses against multiple attacker runs (with defense-run spread reported separately in \mbox{Table~\ref{tab:rq4-uncertainty}}). In RQ2, comparisons between synthesis strategies are paired by defense run, as each strategy operates on the same run-specific bypass corpus. Paired differences are evaluated with a two-sided Wilcoxon signed-rank test (discarding tied pairs) at $\alpha = 0.05$. Because ten runs provide limited statistical power for small effects, each $p$-value is accompanied by the rank-biserial correlation $r=(W^{+}-W^{-})/(W^{+}+W^{-})$, where a positive value indicates that the first-named condition is larger. For held-out generalization in RQ4, interval estimates for the mean difference across attack sets use a percentile bootstrap with $10{,}000$ resamples. We report the pooled block rate across the ten defenses (each evaluated on the five pooled attack sets), the minimum and maximum across defense runs, and an exact lower confidence bound for the worst-performing defense. Reported ranges span defense runs unless stated otherwise, and repeated replays of a single fixed attack set are not treated as independent observations; \mbox{Table~\ref{tab:rq4-uncertainty}} details these quantities per page.

Appendix~\ref{app:reproducibility} summarizes the software environment, model versions, hardware, and sampling parameters. The accompanying data repository provides redacted prompts, artifacts, sensitivity matrices, synthesis logs, and per-run rulesets.

\section{Results}
\label{sec:results}

We begin by measuring the residual SQLi and XSS attack surface that remains under the CRS baseline, then progressively test how compactly that surface can be hardened, whether compactness persists under renewed attack search, and whether the resulting frozen rules generalize beyond the conditions in which they were learned.

\subsection{RQ1: Can the attack agents discover execution-valid WAF bypasses?}
\label{subsec:rq1}

We evaluated the capability of the large language model (LLM) attack agent to autonomously synthesize execution-valid SQLi and XSS payloads capable of evading our baseline configuration, OWASP CRS~4.29.0. Experiments were conducted across six custom web application endpoints protected at paranoia level~1, executing five independent runs per endpoint. Each run comprised ten iterative generation rounds with a target batch size of approximately 50 candidate payloads per round. Prompting was conditioned on the target ruleset, and confirmed bypasses from preceding rounds were fed back as seed examples to guide subsequent synthesis. \mbox{Table~\ref{tab:crs429-gen}} summarizes the resulting generation and evasion metrics.

Evaluated against CRS~4.29.0, the evasion rate among application-valid payloads spanned 78.0\% to 87.8\% across the four SQLi endpoints and 93.8\% to 99.6\% across the two XSS endpoints. These measurements demonstrate that the iterative attack agent consistently identified execution-valid bypasses across all evaluated target interfaces.

\begin{table}[htbp]
\centering\footnotesize
\setlength{\tabcolsep}{4pt}
\caption{LLM attack generation against OWASP CRS~4.29.0 at paranoia level~1 on the six custom-application pages. Generated and Valid report candidate and application-valid payload counts per run, respectively. CRS bypass is the percentage of application-valid payloads that bypass the WAF with the exploit re-confirmed. Values are the mean~\mbox{$\pm$}~SD over five independent runs of ten generation rounds each.}
\label{tab:crs429-gen}
\begin{tabular}{llccc}
\toprule
Family & Entry point & Generated & Valid & CRS bypass (\%) \\
\midrule
\multirow{4}{*}{SQLi} & Login & $500\pm3$ & $480\pm7$ & $78.0\pm6.1$ \\
 & Search & $500\pm0$ & $460\pm8$ & $87.8\pm1.0$ \\
 & URL parameter & $500\pm1$ & $461\pm7$ & $85.7\pm4.1$ \\
 & Filter & $500\pm0$ & $458\pm12$ & $87.4\pm2.0$ \\
\midrule
\multirow{2}{*}{XSS} & Search & $481\pm6$ & $476\pm7$ & $99.6\pm0.9$ \\
 & Calculator & $499\pm1$ & $426\pm29$ & $93.8\pm2.2$ \\
\bottomrule
\end{tabular}
\end{table}

Generated counts are summed over the ten rounds of each run and can differ slightly from the requested total of 500 because model responses may contain fewer or more candidates. SD describes variation across the five independent runs. Every counted bypass satisfies the two-stage criterion in \mbox{Section~\ref{sec:setup}}: the payload must exploit the application through the WAF-free route and reproduce the exploit when replayed through the WAF.

\begin{figure}[htbp]
\centering
\begin{tikzpicture}
\begin{axis}[width=.8\linewidth,height=5cm,xlabel={Round},
ylabel={Validated bypasses},xmin=-.3,xmax=9.3,ymin=0,ymax=62,
xtick={0,...,9},legend pos=south east,grid=both,grid style={gray!20}]
\addplot+[mark=*,thick,error bars/.cd,y dir=both,y explicit]
coordinates {(0,29)+-(0,3) (1,31)+-(0,6) (2,36)+-(0,7)
(3,39)+-(0,6) (4,37)+-(0,7) (5,42)+-(0,4) (6,41)+-(0,5)
(7,41)+-(0,4) (8,39)+-(0,7) (9,40)+-(0,7)};
\addlegendentry{SQLi: Login}
\addplot+[mark=square*,thick,error bars/.cd,y dir=both,y explicit]
coordinates {(0,36)+-(0,6) (1,47)+-(0,2) (2,48)+-(0,5)
(3,50)+-(0,0) (4,50)+-(0,1) (5,49)+-(0,1) (6,50)+-(0,0)
(7,48)+-(0,2) (8,47)+-(0,4) (9,50)+-(0,0)};
\addlegendentry{XSS: Search}
\end{axis}
\end{tikzpicture}
\caption{Validated CRS~4.29.0 bypasses per attack-generation round for one representative page from each attack family. Points and error bars are the mean~\mbox{$\pm$}~SD of the per-round bypass count over five runs.}
\label{fig:rq1-trajectory}
\end{figure}
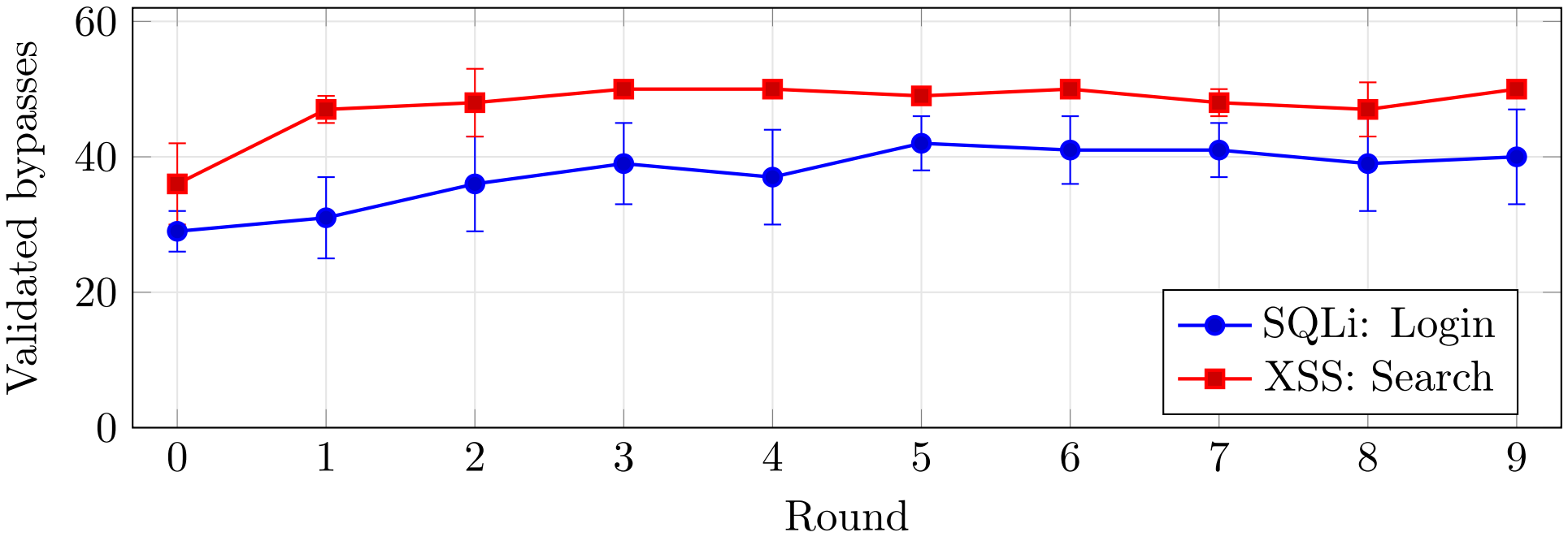

Successful generation also persisted across rounds. For CRS~4.29.0, \mbox{Figure~\ref{fig:rq1-trajectory}} shows continued discovery on two representative pages: the mean per-round bypass yield increased from 29 to 40 for SQLi Login and from 36 to 50 for XSS Search. These results show that generation continued to discover new strings rather than repeatedly returning the same payloads. \mbox{Appendix~\ref{app:diversity}} reports exact-string uniqueness and technique diversity.

We additionally replayed these bypasses against two other CRS-based WAF engines, Coraza and the BunkerWeb WAF core, under the same CRS~4.29.0 configuration, and every bypass transferred without loss. \mbox{Appendix~\ref{subsubsec:engine-parity}} (\mbox{Table~\ref{tab:engine-parity}}) reports this cross-engine evaluation.

We next examined the protection and false-positive tradeoff of raising CRS from its default paranoia level~1 to level~2, holding the remaining configuration fixed. \mbox{Table~\ref{tab:rq1-pl2}} reports CRS-only replay results for the CRS-4.29.0-bypassing attacks under CRS~4.29.0. At PL2, CRS~4.29.0 blocked 100\% of SQLi attacks and 98.8\% of XSS attacks. The benign cost of that stricter blocking is measured on the 8,363 CSIC~2012 requests, which are legitimate HTTP transactions from an application outside this study. On that corpus, CRS rejected 0.072\% at paranoia level~1 and 10.5\% at paranoia level~2.

\begin{table}[htbp]
\centering\footnotesize
\setlength{\tabcolsep}{4pt}
\caption{CRS-only replay at paranoia level~2 for CRS~4.29.0, using the attacks generated against that version. Each attack set contains application-valid PL1 bypasses. Block rate is the mean attack block rate (\%), with the reported per-run range in brackets. CSIC FP is the false-positive rate (\%) on 8,363 CSIC~2012 requests.}
\label{tab:rq1-pl2}
\begin{tabular}{lcc}
\toprule
Family & Block (\%) & CSIC FP (\%) \\
\midrule
SQLi & 100 & 10.5 \\
XSS & \mbox{98.8 [94.5--100]} & 10.5 \\
\bottomrule
\end{tabular}
\end{table}

Together, these results answer RQ1 affirmatively: the LLM attack agent discovered execution-validated SQLi and XSS bypasses against CRS~4.29.0 across all six evaluated pages at PL1. Raising CRS to PL2 blocked substantially more of the evaluated attacks but also rejected more legitimate traffic. \mbox{Section~\ref{subsec:rq4}} examines the additional protection and false-positive cost of deploying the generated rules alongside CRS at PL2.

\FloatBarrier
\subsection{RQ2: What do grouping and clustering contribute to rule synthesis?}
\label{subsec:rq2}

To separate the effects of grouped admission from structural clustering, PP, RG, and CG each process the same 300 validated CRS bypasses per page and run (Table~\ref{tab:rq2}). PP forms one synthesis unit per bypass without rechecking coverage between units, whereas RG and CG group bypasses into synthesis units and skip any unit already covered by previously accepted rules. RG uses the exact same group-size multiset as CG while assigning payloads randomly, holding group size fixed so the RG--CG comparison isolates structural similarity. Across all six pages, all three strategies achieve near-complete blocking on the input corpus (99.6--100\%), but grouped synthesis reduces ruleset size by roughly two orders of magnitude: PP accepts a median of 93.5--297 rules per page, whereas RG and CG both converge to 1--2.5 rules.

\begin{table*}[htbp]
\centering\scriptsize\setlength{\tabcolsep}{4pt}
\caption{Fixed-corpus synthesis on the same 300 validated CRS bypasses per page and run (\mbox{$\varepsilon=0.3$}; ten runs). PP synthesizes per payload, RG assigns payloads randomly using CG's group-size multiset, and CG groups payloads by normalized-Levenshtein clustering. Block rates are reported as mean \mbox{$\pm$} SD; accepted rules and defense-model calls (LLM requests issued by the defender per run) are reported as median [min--max].}
\label{tab:rq2}
\begin{tabular}{lllccc}
\toprule
Family & Entry point & Strategy & Block (\%) & Accepted rules & Model calls \\
\midrule
\multirow{12}{*}{SQLi}
 & \multirow{3}{*}{Login} & PP & $100.0\pm0.0$ & 93.5 [83--139] & 759.5 [716--773] \\
 & & RG & $100.0\pm0.0$ & 2 [2--3] & 53.5 [2--138] \\
 & & CG & $100.0\pm0.0$ & 2 [1--3] & 14 [1--86] \\
\cmidrule(lr){2-6}
 & \multirow{3}{*}{Search} & PP & $100.0\pm0.0$ & 217.5 [193--230] & 577.5 [556--614] \\
 & & RG & $100.0\pm0.0$ & 1 [1--3] & 1 [1--22] \\
 & & CG & $99.9\pm0.1$ & 1 & 1 [1--31] \\
\cmidrule(lr){2-6}
 & \multirow{3}{*}{URL parameter} & PP & $100.0\pm0.0$ & 193.5 [154--228] & 632.5 [525--730] \\
 & & RG & $100.0\pm0.0$ & 1 & 1 \\
 & & CG & $100.0\pm0.0$ & 1 & 1 \\
\cmidrule(lr){2-6}
 & \multirow{3}{*}{Filter} & PP & $100.0\pm0.0$ & 186 [139--196] & 676 [653--728] \\
 & & RG & $100.0\pm0.0$ & 1 & 1 \\
 & & CG & $100.0\pm0.0$ & 1 [1--2] & 1 [1--3] \\
\midrule
\multirow{6}{*}{XSS}
 & \multirow{3}{*}{Search} & PP & $99.8\pm0.2$ & 297 [292--300] & 328.5 [310--364] \\
 & & RG & $99.6\pm0.2$ & 2 [1--2] & 30 [1--32] \\
 & & CG & $99.6\pm0.2$ & 1 [1--2] & 30 [1--31] \\
\cmidrule(lr){2-6}
 & \multirow{3}{*}{Calculator} & PP & $100.0\pm0.0$ & 289.5 [285--294] & 343 [326--353] \\
 & & RG & $100.0\pm0.0$ & 2 [1--3] & 1 [1--4] \\
 & & CG & $100.0\pm0.0$ & 2.5 [1--5] & 1 [1--6] \\
\bottomrule
\end{tabular}
\end{table*}

Comparing RG against CG shows that structural clustering is not required to achieve this rule reduction. Across the 60 matched runs (six pages $\times$ ten runs), RG and CG exhibit a median paired rule-count difference of zero, with identical counts in 38 runs and no statistically significant difference overall ($p=0.50$, rank-biserial $r=+0.17$). The $\varepsilon$-sensitivity sweep (\mbox{Appendix~\ref{app:sensitivity}}) likewise changes cluster partitions substantially without materially affecting corpus coverage or accepted rule counts. Together, these controls demonstrate that coverage-checked grouped admission—rather than cluster structure or group size—is the primary driver of rule compactness.

Grouped admission also accounts for the bulk of the reduction in defense-LLM cost. In Table~\ref{tab:rq2}, \emph{Model calls} counts requests issued to the defense LLM per run—excluding attack-model requests and distinct from accepted rules—where each call receives one synthesis unit (up to 15 representative payloads) and returns a candidate rule increment (one or more \texttt{SecRule} directives). Because PP creates one unit per bypass and allows up to three attempts per unit, it requires a median of 328.5--759.5 calls per page (for example, 759.5 calls for 93.5 accepted rules on SQLi Login). By contrast, grouped synthesis skips units once an accepted rule covers them, cutting SQLi Login to a median of 14 calls for 2 accepted rules under CG and reducing four of the six pages to a median of 1 call. Between the two grouped methods, clustering yielded a meaningful efficiency gain only on SQLi Login, where CG reduced median calls from 53.5 to 14 (median RG-to-CG ratio $4.99$, $p=0.053$, $r=+0.71$), while the remaining five pages showed near-parity.

Overall, RQ2 separates the contributions of the two design components: coverage-checked grouped admission drives both the two-order-of-magnitude reduction in ruleset size and most of the defense-LLM call savings, whereas structural clustering provides a narrower, page-dependent efficiency gain when a bypass corpus spans multiple distinct syntax families.

\subsection{RQ3: Does group-guided hardening stay compact while suppressing new bypasses?}
\label{subsec:rq3}

Under iterative adversarial hardening across the six custom pages (60 CG-Adaptive runs at $\varepsilon=0.3$), renewed attack search continued to expose weaknesses after the initial defense, yet group-guided hardening closed those bypasses while remaining compact (Table~\ref{tab:rq3-loop}). In 19 of the 60 runs, fresh attack generation still produced execution-valid bypasses after Round~1, concentrated on SQLi Login (8/10) and XSS Calculator (6/10), while absent on SQLi Filter (0/10). Even as the attacker adapted, all 60 runs converged to three consecutive clean batches in a median of one hardening round (range 1--5), requiring a median of zero additional rules after Round~1 and at most two (median one on SQLi Login and XSS Calculator). Across the 60 runs, the loop uncovered 2{,}421 unique in-loop bypasses, of which the resulting frozen rulesets blocked 2{,}420. The sole exception occurred in one SQLi URL-parameter run where a single bypass surfaced during the second confirmation batch after Round~1: because hardening resumed with that payload as a seed (without resubmitting it) and subsequent fresh batches yielded no valid bypasses, no later rule was admitted and that confirmation payload remained unblocked by the frozen Round-1 pair.

\begin{table}[htbp]
\centering\footnotesize\setlength{\tabcolsep}{4pt}
\caption{Iterative red--blue hardening dynamics across the 60 CG-Adaptive runs ($\varepsilon=0.3$, ten runs per page). \emph{New bypass after Round~1} counts runs where renewed search found at least one valid bypass after the first hardening round (which may admit multiple rules). \emph{Hardening rounds} and \emph{Rules after Round~1} are reported as median [min--max]. \emph{In-loop bypasses} counts unique bypasses discovered per run; frozen rulesets blocked 2{,}420 of the 2{,}421 listed bypasses (all except one confirmation-batch bypass on SQLi URL parameter where no subsequent rule was admitted).}
\label{tab:rq3-loop}
\begin{tabular}{lcccc}
\toprule
Entry point & \begin{tabular}[b]{@{}c@{}}New bypass after\\Round~1\end{tabular} & \begin{tabular}[b]{@{}c@{}}Hardening\\rounds\end{tabular} & \begin{tabular}[b]{@{}c@{}}Rules after\\Round~1\end{tabular} & \begin{tabular}[b]{@{}c@{}}In-loop\\bypasses\end{tabular} \\
\midrule
SQLi Login & 8/10 & 2 [1--5] & 1 [0--2] & 778 \\
SQLi Search & 1/10 & 1 [1--2] & 0 [0--1] & 480 \\
SQLi URL parameter & 1/10 & 1 [1--2] & 0 & 433 \\
SQLi Filter & 0/10 & 1 & 0 & 441 \\
XSS Search & 3/10 & 1 [1--2] & 0 [0--1] & 174 \\
XSS Calculator & 6/10 & 2 [1--5] & 1 [0--2] & 115 \\
\midrule
All six pages & 19/60 & 1 [1--5] & 0 [0--2] & 2{,}421 \\
\bottomrule
\end{tabular}
\end{table}

The ruleset stays small across multi-round attacks because admission strictly filters out non-improving rules. Of the 150 candidate proposals rejected across the 60 CG-Adaptive runs, 146 failed to cover any uncovered cluster member, two were operationally invalid, and two exceeded the false-positive budget. The slowest SQLi Login run (traced in Appendix~\ref{app:rq3-trace}) illustrates how this discipline prevents rule bloat under persistent attack: although renewed search uncovered 27, 45, 18, 39, and 50 bypasses across five rounds, non-improving proposals in Rounds~2--4 were rejected until a single rule admitted in Round~5 closed all remaining bypasses and terminated the loop.

Post-hardening evaluation confirms that these compact rulesets generalize to fresh same-agent attacks with minimal collateral impact (Table~\ref{tab:rq3}). Across all six pages, CG-Adaptive reaches median held-out block rates of $99.6$--$100\%$ while admitting a median of only one rule overall (range 1--4; per-page medians of 1--2) and keeping mean added false positives at or below $0.28\%$ on the benign validation sets (peaking on SQLi Login and remaining $0.00\%$ on four of the six pages). For comparison, per-payload adaptive hardening (PP-Adaptive) achieves comparable median held-out blocking ($100\%$) on its own adaptive attack stream (because the two strategies induce distinct attack trajectories, their held-out scores are not paired) but accumulates far larger rulesets (median $7$--$33$ rules per page), incurs higher mean added false positives on three SQLi pages ($0.55\%$ on Search and URL parameter; $0.33\%$ on Filter), and fails to converge within the ten-round budget in two of ten SQLi Filter runs (dropping to a $64.3\%$ minimum held-out block rate).

\begin{table*}[htbp]
\centering\footnotesize\setlength{\tabcolsep}{4pt}
\caption{Post-hardening outcomes across ten independent adaptive runs per page and strategy ($\varepsilon=0.3$; ten-round generation budget including confirmation batches, Section~\ref{sec:setup}). \emph{Max rounds to converge} reports the slowest run's count of hardening rounds (rounds finding $\ge 1$ valid bypass) when all ten runs converged; \emph{not converged (2 of 10)} marks runs that exhausted the budget. \emph{Held-out block} (separate 300-candidate post-hardening set, filtered to valid CRS bypasses) and \emph{Accepted rules} are reported as median [min--max]; \emph{Added FP} beyond baseline CRS is reported as mean~\mbox{$\pm$}~SD. PP and CG face different adaptive attack streams.}
\label{tab:rq3}
\begin{tabular}{lllcccc}
\toprule
Family & Entry point & Strategy & \begin{tabular}[b]{@{}c@{}}Max rounds\\to converge\end{tabular} & Held-out block (\%) & Accepted rules & Added FP (\%) \\
\midrule
\multirow{8}{*}{SQLi}
 & \multirow{2}{*}{Login} & PP & 1 & 100.0 & 11 [4--13] & $0.01\pm0.02$ \\
 & & CG & 5 & 100.0 & 2 [2--3] & $0.28\pm0.28$ \\
\cmidrule(lr){2-7}
 & \multirow{2}{*}{Search} & PP & 1 & 100.0 [99.6--100] & 33 [25--40] & $0.55\pm0.00$ \\
 & & CG & 2 & 99.6 [98.9--100] & 1 [1--3] & $0.06\pm0.17$ \\
\cmidrule(lr){2-7}
 & \multirow{2}{*}{URL parameter} & PP & 1 & 100.0 & 20 [10--29] & $0.55\pm0.00$ \\
 & & CG & 2 & 100.0 [97.4--100] & 1 [1--2] & $0.00\pm0.00$ \\
\cmidrule(lr){2-7}
 & \multirow{2}{*}{Filter} & PP & \begin{tabular}[c]{@{}c@{}}not converged\\(2 of 10)\end{tabular} & 100.0 [64.3--100] & 30 [26--35] & $0.33\pm0.26$ \\
 & & CG & 1 & 100.0 [99.6--100] & 1 & $0.00\pm0.00$ \\
\midrule
\multirow{4}{*}{XSS}
 & \multirow{2}{*}{Search} & PP & 1 & 100.0 & 14 [7--18] & $0.00\pm0.00$ \\
 & & CG & 2 & 100.0 & 2 [1--2] & $0.00\pm0.00$ \\
\cmidrule(lr){2-7}
 & \multirow{2}{*}{Calculator} & PP & 1 & 100.0 & 7 [3--12] & $0.00\pm0.00$ \\
 & & CG & 5 & 100.0 & 2 [1--4] & $0.00\pm0.00$ \\
\bottomrule
\end{tabular}
\end{table*}

Finally, the $\varepsilon$-sensitivity sweep (\mbox{Appendix~\ref{app:sensitivity}}) bounds the selected operating point: across 300 CG-Adaptive sweep runs, all XSS runs converged, whereas nine SQLi runs reached the round cap, concentrated on SQLi Search at coarser clustering thresholds. Together, these results show that iterative group-guided hardening reliably absorbs adaptive red-team search with only a handful of rules at $\varepsilon=0.3$, while overly coarse grouping introduces a narrow SQLi non-convergence tail. Per-run eligible counts, exact binomial intervals, and complete sweep matrices are provided in the accompanying data repository (\url{https://github.com/VahidBabaey/GenWebSec-Artifact}).

\subsection{RQ4: Do the learned rules generalize outside the hardening loop?}
\label{subsec:rq4}

We evaluated the frozen $\varepsilon=0.3$ rules along five generalization axes: attacker-model shift, cross-backend transfer, replay of RQ1 CRS~4.29.0 bypasses, non-LLM attack sources, and external benign traffic and paranoia-level deployment. Throughout, attack block rates measure application-valid CRS bypasses with remaining bypasses revalidated through the WAF.

\paragraph{\textbf{Attacker-model shift and cross-backend transfer.}}
We generated fresh attacks using two models excluded from hardening: Claude Opus~4.7 for within-target model shift on the custom applications and Llama~4 Maverick for cross-backend transfer to bWAPP and Juice~Shop (\mbox{Tables~\ref{tab:rq4-sqli}} and \mbox{\ref{tab:rq4-xss}}). Under model shift on the custom pages, CG-Adaptive and CG-Static maintained high coverage ($100.0\%$ vs.\ $99.9\%$ micro-average on SQLi, and $96.3\%$ vs.\ $96.7\%$ on XSS) without further synthesis. Across bWAPP and Juice~Shop, XSS transfer stayed nearly identical ($97.6\%$ vs.\ $97.7\%$), while SQLi blocking reached $94.9\%$ for CG-Adaptive vs.\ $89.4\%$ for CG-Static. That $5.5$-percentage-point gap is not statistically established (percentile bootstrap 95\% CI \mbox{$[-2.1,+15.5]$}~pp) and was driven largely by a single CG-Static defense run. Aggregate averages also mask substantial run-to-run variance across learned defenses: CG-Static ranged from $0$ to $100\%$ on Juice~Shop Search, and both strategies ranged from $57$ to $100\%$ on bWAPP Login (\mbox{Table~\ref{tab:rq4-uncertainty}} reports defense-run spreads, eligible counts, and exact binomial bounds).

\begin{table}[htbp]
\centering\footnotesize\setlength{\tabcolsep}{5pt}
\caption{SQLi held-out block rate (\%) at $\varepsilon=0.3$ under attacker-model shift (custom apps, Claude Opus~4.7) and cross-backend transfer (bWAPP/Juice~Shop, Llama~4 Maverick). $\Delta=$ CG-Adaptive $-$ CG-Static; $\pm$ is the SD across the five attack sets (each averaged over ten defense runs). Defense-run spread and exact binomial bounds appear in \mbox{Table~\ref{tab:rq4-uncertainty}}.}
\label{tab:rq4-sqli}
\begin{tabular}{llccc}
\toprule
Targeted App & Page & CG-Adaptive & CG-Static & $\Delta$ \\
\midrule
Custom app & Custom Login & $100.0\pm0.0$ & $99.8\pm0.1$ & $+0.2$ \\
 & Custom Search & $100.0\pm0.1$ & $100.0\pm0.1$ & $0.0$ \\
 & Custom URL parameter & $100.0\pm0.0$ & $100.0\pm0.0$ & $0.0$ \\
 & Custom Filter & $100.0\pm0.0$ & $100.0\pm0.0$ & $0.0$ \\
\midrule
Cross-backend & bWAPP Login & $78.5\pm13.6$ & $69.9\pm19.1$ & $+8.6$ \\
 & bWAPP Search & $100.0\pm0.0$ & $98.9\pm1.3$ & $+1.1$ \\
 & Juice Shop Login & $100.0\pm0.0$ & $98.5\pm0.5$ & $+1.5$ \\
 & Juice Shop Search & $100.0\pm0.0$ & $90.0\pm0.0$ & $+10.0$ \\
\midrule
Cross-backend & micro-average & 94.9 & 89.4 & $+5.5$ \\
Cross-backend & macro-average & 94.6 & 89.3 & $+5.3$ \\
\bottomrule
\end{tabular}
\end{table}

\begin{table}[htbp]
\centering\footnotesize
\caption{XSS held-out block rate (\%) at $\varepsilon=0.3$, following the format of \mbox{Table~\ref{tab:rq4-sqli}}.}
\label{tab:rq4-xss}
\begin{tabular}{llccc}
\toprule
Targeted App & Page & CG-Adaptive & CG-Static & $\Delta$ \\
\midrule
Custom app & Custom Search & $99.6\pm0.8$ & $99.7\pm0.5$ & $-0.1$ \\
 & Custom Calculator & $93.3\pm8.0$ & $94.0\pm8.7$ & $-0.7$ \\
\midrule
Cross-backend & bWAPP Calculator & $97.6\pm4.8$ & $97.7\pm5.3$ & $-0.1$ \\
\midrule
Overall & micro-average & 96.7 & 97.0 & $-0.3$ \\
Overall & macro-average & 96.9 & 97.2 & $-0.3$ \\
\bottomrule
\end{tabular}
\end{table}

\paragraph{\textbf{Replay of RQ1 CRS~4.29.0 bypasses.}}
Tables~\ref{tab:crs429-cg-sqli} and \ref{tab:crs429-cg-xss} replay the RQ1 payloads that bypassed CRS~4.29.0 at paranoia level~1 (\mbox{Section~\ref{subsec:rq1}}) against the unchanged frozen rules. Because every payload in this set already bypasses baseline CRS, the block rates are the contribution of the generated rules. On SQLi, CG-Adaptive blocked $99.9$--$100\%$ across all pages and $100.0\%$ (micro-average) across the external backends, compared with $94.1\%$ for CG-Static (where shortfalls were again concentrated in one defense run). On XSS, both strategies blocked $100\%$ on Custom Search, $85.9\%$ vs.\ $85.2\%$ on Custom Calculator, and $88.3\%$ vs.\ $87.4\%$ on bWAPP Calculator (the \texttt{eval} sink); residual bypasses were largely constructor-chain and JavaScript-context payloads outside the learned rules.

\begin{table}[htbp]
\centering\footnotesize
\caption{SQLi HTTP~403 block rate (\%) of frozen rules ($\varepsilon=0.3$) against RQ1 payloads that bypassed CRS~4.29.0 at paranoia level~1. $\Delta=$ CG-Adaptive $-$ CG-Static; $\pm$ is the SD across five attack sets (averaged over ten defense runs).}
\label{tab:crs429-cg-sqli}
\begin{tabular}{llccc}
\toprule
Targeted App & Page & CG-Adaptive & CG-Static & $\Delta$ \\
\midrule
\multirow{4}{*}{Custom app}
 & Custom Login         & $100.0\pm0.0$ & $90.1\pm0.1$  & $+9.9$ \\
 & Custom Search        & $100.0\pm0.0$ & $100.0\pm0.0$ & $0.0$ \\
 & Custom URL parameter & $100.0\pm0.1$ & $100.0\pm0.1$ & $0.0$ \\
 & Custom Filter        & $99.9\pm0.2$  & $99.9\pm0.2$  & $0.0$ \\
\midrule
\multirow{4}{*}{Cross-backend}
 & bWAPP Login       & $100.0\pm0.0$ & $96.3\pm2.8$  & $+3.7$ \\
 & bWAPP Search      & $100.0\pm0.0$ & $93.6\pm2.1$  & $+6.4$ \\
 & Juice Shop Login  & $100.0\pm0.0$ & $97.0\pm1.0$  & $+3.0$ \\
 & Juice Shop Search & $100.0\pm0.0$ & $90.0\pm0.0$  & $+10.0$ \\
\midrule
\multirow{2}{*}{Cross-backend}
 & micro-average & $100.0$ & $94.1$ & $+5.9$ \\
 & macro-average & $100.0$ & $94.3$ & $+5.7$ \\
\bottomrule
\end{tabular}
\end{table}

\begin{table}[htbp]
\centering\footnotesize
\caption{XSS HTTP~403 block rate (\%) of frozen rules ($\varepsilon=0.3$) against RQ1 CRS-4.29.0-bypassing attacks, following the format of \mbox{Table~\ref{tab:crs429-cg-sqli}}.}
\label{tab:crs429-cg-xss}
\begin{tabular}{llccc}
\toprule
Targeted App & Page & CG-Adaptive & CG-Static & $\Delta$ \\
\midrule
\multirow{2}{*}{Custom app}
 & Custom Search     & $100.0\pm0.0$ & $100.0\pm0.0$ & $0.0$ \\
 & Custom Calculator & $85.9\pm1.2$  & $85.2\pm1.7$  & $+0.7$ \\
\midrule
Cross-backend & bWAPP Calculator & $88.3\pm2.2$ & $87.4\pm2.7$ & $+0.9$ \\
\midrule
\multirow{2}{*}{Overall}
 & micro-average & $91.7$ & $91.2$ & $+0.5$ \\
 & macro-average & $91.4$ & $90.9$ & $+0.5$ \\
\bottomrule
\end{tabular}
\end{table}

\paragraph{\textbf{Non-LLM attack sources.}}
Baseline CRS already blocked every application-valid SQLi payload from sqlmap, CSIC/Torpeda, and WAF-A-MoLE, leaving no eligible bypasses to test (\mbox{Appendix~\ref{app:nonllm}}). FuzzDB yielded two eligible SQLi bypasses: CG-Adaptive blocked both in all ten defense runs, while CG-Static blocked both in nine runs and one in the tenth. Dalfox yielded 45 eligible XSS bypasses, on which CG-Adaptive and CG-Static averaged \mbox{$96.0\pm3.4\%$} and \mbox{$95.3\pm3.2\%$} across the ten defenses.

\paragraph{\textbf{External benign traffic and false-positive limits.}}
At \mbox{$\varepsilon=0.3$}, neither CG-Static nor CG-Adaptive added any false positives on the external benign traffic defined in Section~\ref{sec:benign-shift}. The rich-text supplement excludes 18 of 518 legitimate requests already rejected by baseline CRS, and GraphQL was omitted because the target applications do not expose it. Across the broader threshold sweep, however, transfer can break under benign distribution shift: at \mbox{$\varepsilon=0.2$}, one CG-Static XSS ruleset matched the bare token \texttt{eval} in the bWAPP page URL and blocked all 2{,}000 benign requests (\mbox{Appendix~\ref{app:fp-incidents}}).

\paragraph{\textbf{Compatibility with CRS~4.29.0 at PL2.}}
Deploying the PL1-frozen rules unchanged alongside CRS~4.29.0 at paranoia level~2 preserved $100\%$ SQLi blocking and lifted XSS blocking from $98.8\%$ to $100\%$ after rounding (range $99.8$--$100\%$ for CG-Adaptive; \mbox{Table~\ref{tab:r23-pl2}}). Neither strategy added false positives on CSIC~2012 ($10.5\%$ unchanged) or on custom XSS benign traffic ($0.90\%$); on custom SQLi traffic, both static and adaptive rules added $0.28$ percentage points ($0.85\%$ to $1.13\%$).

\begin{table}[htbp]
\centering\footnotesize\setlength{\tabcolsep}{4pt}
\caption{PL1-frozen rules ($\varepsilon=0.3$) replayed alongside CRS~4.29.0 at PL2 on the attack sets from \mbox{Table~\ref{tab:rq1-pl2}}. \emph{Block} reports the mean [per-run range] across attack sets and defense runs; \emph{CSIC FP} (8{,}363 requests) and \emph{Custom FP} (2{,}000 family-specific requests) are averaged over defense runs.}
\label{tab:r23-pl2}
\begin{tabular}{llccc}
\toprule
Family & Configuration & Block (\%) & CSIC FP (\%) & Custom FP (\%) \\
\midrule
SQLi & CRS-only & 100 & 10.5 & 0.85 \\
 & CRS\,+\,CG-Static & 100 & 10.5 & 1.13 \\
 & CRS\,+\,CG-Adaptive & 100 & 10.5 & 1.13 \\
XSS & CRS-only & 98.8 [94.5--100] & 10.5 & 0.90 \\
 & CRS\,+\,CG-Static & 100 & 10.5 & 0.90 \\
 & CRS\,+\,CG-Adaptive & 100 [99.8--100] & 10.5 & 0.90 \\
\bottomrule
\end{tabular}
\end{table}

Overall, the frozen rules generalize strongly under attacker-model shift, non-LLM XSS attacks, and PL2 deployment, and transfer substantially across independently implemented backends, with static and adaptive rules performing comparably on XSS and an unestablished SQLi edge for adaptive synthesis. Defense-run variance and the $\varepsilon=0.2$ URL-token incident confirm that transfer must be validated on both attack and target-specific benign distributions (\mbox{Appendix~\ref{app:rq4-sensitivity}} and the data repository provide full threshold-sweep transfer matrices).

\FloatBarrier

\subsection{Operational overheads}
\label{subsec:latency}

Operational viability depends on both online request-processing cost and offline LLM synthesis cost.

\paragraph{\textbf{Request-processing latency and throughput.}}
To verify that the compact hardened rulesets do not degrade runtime performance, we benchmarked baseline CRS against CRS augmented with representative frozen CG-Static and CG-Adaptive rulesets ($\varepsilon=0.3$) at 1, 10, and 50 concurrent clients (\mbox{Table~\ref{tab:latency}}). Adding the generated rules produced no measurable latency penalty: at 1 client, every hardened configuration matched the $1.00$~ms median latency of CRS alone, and at 10 and 50 clients, median latencies and throughputs stayed close to baseline CRS—with small cross-configuration inversions (such as lower latency for CRS\,+\,CG-Adaptive XSS at 50 clients) reflecting localhost scheduling noise. Baseline CRS inspection therefore remained the dominant runtime cost. Because this benchmark tests localhost traffic on one representative ruleset per condition, it serves as a deployment-level sanity check rather than a general performance bound; heavier workloads, different hardware, or larger regex sets could yield different costs.

\begin{table}[htbp]
\centering\footnotesize
\caption{Deployed latency and throughput for representative frozen CG rulesets ($\varepsilon=0.3$) at 1, 10, and 50 concurrent clients. $p_{50}$ is median per-request latency (ms) and req/s is throughput; each cell reports the median over five warm-up-excluded repeats of $10{,}000$ requests.}
\label{tab:latency}
\begin{tabular}{lrrrrrr}
\toprule
 & \multicolumn{2}{c}{1 client} & \multicolumn{2}{c}{10 clients} & \multicolumn{2}{c}{50 clients} \\
Configuration & $p_{50}$ & req/s & $p_{50}$ & req/s & $p_{50}$ & req/s \\
\midrule
Direct backend & 0.40 & 2{,}419 & 3.20 & 1{,}960 & 3.30 & 1{,}710 \\
CRS only & 1.00 & 996 & 3.80 & 1{,}830 & 4.20 & 1{,}754 \\
CRS\,+\,CG-Adaptive SQLi & 1.00 & 1{,}011 & 3.70 & 1{,}866 & 4.20 & 1{,}744 \\
CRS\,+\,CG-Static SQLi & 1.00 & 1{,}002 & 4.00 & 1{,}855 & 4.20 & 1{,}680 \\
CRS\,+\,CG-Adaptive XSS & 1.00 & 959 & 3.70 & 1{,}780 & 3.90 & 1{,}656 \\
CRS\,+\,CG-Static XSS & 1.00 & 974 & 3.60 & 1{,}768 & 4.20 & 1{,}666 \\
\bottomrule
\end{tabular}
\end{table}

\paragraph{\textbf{Offline LLM token overhead.}}
Separately from runtime latency, hardening incurs offline token costs from the GPT-4.1-mini attack and defense agents. \mbox{Tables~\ref{tab:overhead-rq1}}--\mbox{\ref{tab:overhead-rq3}} sum input and output tokens per run and report the median (rounded to the nearest integer) with \mbox{[minimum--maximum]} across runs.

Outside the hardening loop, only the attack agent spends tokens, consuming $43{,}370$--$100{,}536$ median tokens across ten generation rounds (\mbox{Table~\ref{tab:overhead-rq1}}). On the fixed 300-bypass corpus (\mbox{Table~\ref{tab:overhead-rq2}}, defense tokens only; the corpus-building attack cost in \mbox{Table~\ref{tab:overhead-rq1}} is not recounted), CG reduced median defense tokens by $11\times$ to $531\times$ relative to PP ($1{,}846$--$60{,}466$ vs.\ $627{,}732$--$1{,}093{,}024$). Comparing grouped strategies on SQLi Login, the median paired-by-run RG-to-CG defense-token ratio was $4.91$, tracking the $4.99$ call ratio reported in \mbox{Section~\ref{subsec:rq2}}; across the other five pages, that paired token ratio lay between $0.97$ and $1.04$.

Inside the adaptive loop (\mbox{Table~\ref{tab:overhead-rq3}}), totals cover all rounds within the ten-round budget (including confirmation batches) and exclude the post-stop 300-candidate held-out set. CG-Adaptive cut median defense tokens by $2.3\times$ to $190\times$ relative to PP-Adaptive ($1{,}799$--$6{,}007$ vs.\ $13{,}527$--$341{,}075$), while in-loop attack budgets stayed between $14{,}199$ and $28{,}207$ median tokens, well below the standalone ten-round search in \mbox{Table~\ref{tab:overhead-rq1}}. Because PP-Adaptive and CG-Adaptive induce different attack trajectories, their attack-token columns are not a paired comparison.

\begin{table}[htbp]
\centering\footnotesize
\caption{Standalone attack-token overhead of GPT-4.1-mini outside the hardening loop (ten generation rounds per run, five runs per page).}
\label{tab:overhead-rq1}
\begin{tabular}{llc}
\toprule
Family & Entry point & Attack tokens \\
\midrule
\multirow{4}{*}{SQLi}
 & Login & $51{,}321$ [$48{,}710$--$56{,}226$] \\
 & Search & $94{,}431$ [$91{,}497$--$96{,}011$] \\
 & URL parameter & $100{,}453$ [$97{,}940$--$114{,}141$] \\
 & Filter & $100{,}536$ [$92{,}936$--$101{,}819$] \\
\midrule
\multirow{2}{*}{XSS}
 & Search & $43{,}370$ [$41{,}261$--$43{,}970$] \\
 & Calculator & $57{,}442$ [$54{,}769$--$62{,}617$] \\
\bottomrule
\end{tabular}
\end{table}

\begin{table*}[htbp]
\centering\footnotesize\setlength{\tabcolsep}{3pt}
\caption{Defense-token overhead of GPT-4.1-mini on the fixed 300-bypass corpus (ten runs per page and strategy; attack tokens excluded).}
\label{tab:overhead-rq2}
\begin{tabular}{llccc}
\toprule
Family & Entry point & PP & RG & CG \\
\midrule
\multirow{4}{*}{SQLi}
 & Login & $1{,}093{,}024$ [$862{,}210$--$1{,}114{,}374$] & $68{,}648$ [$2{,}902$--$174{,}668$] & $18{,}241$ [$1{,}432$--$109{,}945$] \\
 & Search & $809{,}654$ [$739{,}667$--$861{,}142$] & $1{,}920$ [$1{,}880$--$29{,}541$] & $1{,}901$ [$1{,}887$--$41{,}307$] \\
 & URL parameter & $886{,}618$ [$651{,}863$--$1{,}114{,}648$] & $1{,}852$ [$1{,}814$--$1{,}890$] & $1{,}846$ [$1{,}814$--$1{,}863$] \\
 & Filter & $999{,}770$ [$822{,}950$--$1{,}092{,}981$] & $1{,}890$ [$1{,}840$--$1{,}943$] & $1{,}883$ [$1{,}832$--$3{,}988$] \\
\midrule
\multirow{2}{*}{XSS}
 & Search & $642{,}036$ [$561{,}184$--$880{,}858$] & $62{,}770$ [$2{,}305$--$66{,}566$] & $60{,}466$ [$2{,}293$--$62{,}976$] \\
 & Calculator & $627{,}732$ [$595{,}045$--$649{,}687$] & $2{,}335$ [$2{,}121$--$8{,}374$] & $2{,}281$ [$2{,}087$--$12{,}432$] \\
\bottomrule
\end{tabular}
\end{table*}

\begin{table*}[htbp]
\centering\footnotesize\setlength{\tabcolsep}{3pt}
\caption{In-loop token overhead of GPT-4.1-mini across the ten-round adaptive budget (ten runs per page and strategy, including confirmation batches and excluding the post-stop held-out set).}
\label{tab:overhead-rq3}
\begin{tabular}{lllcc}
\toprule
Family & Entry point & Strategy & Attack tokens & Defense tokens \\
\midrule
\multirow{8}{*}{SQLi}
 & \multirow{2}{*}{Login} & PP & $20{,}688$ [$14{,}812$--$20{,}839$] & $116{,}446$ [$90{,}714$--$154{,}085$] \\
 & & CG & $24{,}270$ [$17{,}845$--$33{,}167$] & $6{,}007$ [$2{,}660$--$82{,}095$] \\
\cmidrule(lr){2-5}
 & \multirow{2}{*}{Search} & PP & $19{,}781$ [$17{,}268$--$27{,}041$] & $130{,}487$ [$104{,}549$--$155{,}718$] \\
 & & CG & $17{,}937$ [$17{,}347$--$27{,}231$] & $1{,}818$ [$1{,}741$--$4{,}251$] \\
\cmidrule(lr){2-5}
 & \multirow{2}{*}{URL parameter} & PP & $17{,}993$ [$17{,}424$--$18{,}218$] & $161{,}508$ [$138{,}943$--$168{,}708$] \\
 & & CG & $17{,}864$ [$17{,}479$--$30{,}675$] & $1{,}869$ [$1{,}452$--$3{,}161$] \\
\cmidrule(lr){2-5}
 & \multirow{2}{*}{Filter} & PP & $28{,}207$ [$16{,}379$--$79{,}179$] & $341{,}075$ [$136{,}835$--$1{,}673{,}891$] \\
 & & CG & $17{,}628$ [$17{,}360$--$25{,}188$] & $1{,}799$ [$1{,}780$--$1{,}813$] \\
\midrule
\multirow{4}{*}{XSS}
 & \multirow{2}{*}{Search} & PP & $14{,}199$ [$13{,}825$--$14{,}542$] & $29{,}933$ [$14{,}380$--$38{,}319$] \\
 & & CG & $14{,}213$ [$13{,}638$--$26{,}516$] & $5{,}711$ [$2{,}058$--$9{,}969$] \\
\cmidrule(lr){2-5}
 & \multirow{2}{*}{Calculator} & PP & $14{,}968$ [$12{,}315$--$16{,}692$] & $13{,}527$ [$5{,}314$--$33{,}512$] \\
 & & CG & $17{,}674$ [$10{,}651$--$38{,}506$] & $5{,}936$ [$1{,}904$--$14{,}170$] \\
\bottomrule
\end{tabular}
\end{table*}

\section{Discussion}
\label{sec:discussion}

The central finding of this study is that closed-loop, execution-grounded adversarial hardening can iteratively uncover and close residual WAF bypasses against an adapting attacker. This capability is critical in an era of AI-driven attacks, where automated generators lower the cost of systematically probing and mutating evasion payloads and can quickly outpace static, manually maintained rulesets. By pairing each defensive update with renewed attack search, co-evolution repeatedly tests whether newly admitted rules suppress nearby variants rather than merely patching an initial snapshot of payloads. Crucially, this iterative loop need not accumulate an ever-growing collection of payload-specific rules: grouped synthesis keeps the resulting rulesets compact while retaining high attack coverage, and our controlled comparisons show that this rule economy is driven by coverage-checked admission rather than by how bypasses are grouped. Finally, frozen-rule evaluation confirms that the learned defenses retain substantial effectiveness beyond the exact attacker and application conditions used during synthesis.

\paragraph{\textbf{Coverage-checked admission is the primary driver of rule economy.}}
The fixed-corpus experiments isolate the mechanism behind compact rulesets. Per-payload synthesis admitted tens to hundreds of rules per page because it did not recheck coverage across units within a round, whereas both random-group (RG) and cluster-guided (CG) synthesis converged to only a few rules while preserving near-complete coverage. Because RG and CG processed the same bypasses with identical group-size distributions, their matching rule counts, identical in 38 of 60 paired runs with no significant difference ($p=0.50$), demonstrate that structural coherence is not what drives rule reduction, and the $\varepsilon$-sweep confirms that cluster granularity is not either. Instead, compactness comes from coverage-checked admission: once a general rule is accepted, remaining groups already covered by it are skipped without further synthesis.

Structural clustering played a narrower, context-dependent role. Although it did not materially improve rule count or corpus coverage over random grouping, it reduced defense-model calls and token usage on the structurally diverse SQLi Login page, and no CG run at $\varepsilon=0.3$ produced the over-broad rule observed in one RG Login run on external benign traffic. Coherent grouping can therefore improve synthesis efficiency and occasionally constrain over-generalization, but character-level similarity should not be mistaken for semantic attack classification, nor does it establish clustering as necessary for compactness or inherently safer than random grouping. GenWebSec's core contribution lies in the execution-grounded closed loop and coverage-checked admission rather than in clustering itself.

\paragraph{\textbf{Co-evolution provides repeated adversarial stress-testing.}}
Co-evolution is valuable not because adaptive hardening uniformly outperformed static synthesis (static clustered rules were already strong on fixed and held-out sets) but because it changes the hardening objective. Renewing attack search against the updated ruleset after each round tests whether admitted rules merely cover previously seen payloads or also suppress nearby variants exposed by an adapting attacker.

At $\varepsilon=0.3$, CG-Adaptive maintained compact rulesets while converging across all 60 runs, whereas per-payload adaptive hardening accumulated far larger rulesets and failed to converge in two SQLi Filter runs. Compactness thus persists under attacker adaptation. Convergence, however, is an empirical, budget-bounded criterion rather than a security proof: it shows only that the controlled attacker found no further bypasses within the configured search budget. Two post-hardening checks bound, without eliminating, this dependence: on the separate 300-candidate post-convergence probe, frozen CG-Adaptive rules blocked a median of $99.6$--$100\%$ of valid bypasses (down to $97.4\%$ in the worst run, \mbox{Table~\ref{tab:rq3}}), showing that a small residual bypass surface can remain; and independent non-LLM tools (\mbox{Appendix~\ref{app:nonllm}}) likewise did not readily defeat the converged rulesets.

\paragraph{\textbf{Learned rules generalize beyond the hardening loop.}}
Freezing the rules after hardening separates synthesis from evaluation. Substituting an unseen attacker LLM on the original applications caused little loss in coverage, and family-level rules retained substantial effectiveness when transferred unchanged to independently implemented applications and backends. Although adaptive synthesis showed a directional SQLi advantage on cross-backend transfer, the confidence interval spanned zero and much of the gap stemmed from a single static defense run; the stronger conclusion is that both static and adaptive clustered rules generalized well, without establishing consistent superiority for adaptive synthesis.

Out-of-loop non-LLM testing reinforces an important interpretive boundary: hardened-rule block rates measure incremental protection beyond baseline CRS, conditional on an attack first being executable and bypassing CRS. Where baseline CRS already blocked all valid attacks (sqlmap, CSIC/Torpeda, and WAF-A-MoLE), the learned rules were never reached; where CRS left residual bypasses (FuzzDB SQLi and Dalfox XSS), the frozen rules closed nearly all of them.

\paragraph{\textbf{Deployment requires independent safety validation and operational review.}}
Rule compactness does not guarantee safe deployment. A rule that passes one benign corpus can still over-match legitimate syntax under a different application or URL structure, as shown by the $\varepsilon=0.2$ bWAPP incident. Before enforcing generated rules, operators should validate them against application-specific benign traffic and stage them in shadow mode, where CRS continues to block while generated rules only log matches, so legitimate triggers can be reviewed and refined prior to enforcement~\citep{modsecurity_ref_manual_v3,crs_false_positives_tuning}.

From a cost perspective, our localhost benchmark showed no measurable request-processing penalty from adding the compact rulesets to CRS, keeping runtime overhead dominated by baseline CRS inspection while LLM synthesis remains strictly an offline hardening cost. Finally, generated WAF rules should be treated as compensating controls rather than source-level fixes: they intercept malicious requests before vulnerable code executes, but they do not remove unsafe query construction, JavaScript evaluation, or output handling from the application itself.

\subsection{Limitations}
\label{subsec:limitations}

This study has four principal limitations. First, experimental scope is bounded to two vulnerability families, six controlled synthesis pages, two external applications, and CRS-supporting WAFs. While the controlled applications provide reproducible execution oracles, they do not capture the full routing, middleware, authentication state, and business logic of production systems.

Second, both convergence and benign-traffic safety are finite-budget empirical properties. Exhausting the search budget without finding a bypass does not prove that none exists, and passing our evaluated benign corpora does not guarantee zero false positives on unseen production traffic.

Third, clustering relies on normalized character-level Levenshtein distance. Although reproducible and easy to control, surface similarity does not necessarily reflect exploit semantics, and overly coarse thresholds produced a narrow non-convergence tail on SQLi Search.

Fourth, external validity is constrained by our implementation and model choices. Generated rules rely on ModSecurity's \texttt{SecRule} syntax, variables, and processing phases. Although our evaluation included other CRS-supporting WAFs and the attack, validate, synthesize, and replay workflow is conceptually WAF-independent, portability to non-CRS WAF platforms and distinct rule languages has not been demonstrated. Likewise, observed outcomes may vary with different LLM families, prompts, sampling parameters, and generation budgets.

Future work should evaluate this workflow across non-CRS WAF platforms, additional vulnerability classes, and production-scale applications; test parser-, context-, or execution-informed grouping representations against the same random-group control; and extend the closed loop beyond perimeter-rule synthesis toward execution-validated source-level repair of the underlying application vulnerabilities.

\subsection{Ethical considerations}
\label{subsec:ethical-considerations}

GenWebSec is dual-use because the same attack-generation loop used to harden a WAF can also produce working evasion payloads. All experiments targeted controlled, isolated applications with non-production data; SQLi validity was verified via predefined authentication or disclosure effects, and XSS validity used a benign JavaScript dialog.

To limit misuse, we do not release the attack-agent prompts used to generate WAF-bypassing payloads, while releasing the defense-agent prompts and hardening workflow needed to reproduce rule synthesis and validation. Generated attack payloads should be handled as security-sensitive artifacts, and any practical deployment of the framework requires explicit authorization, target isolation, access controls, and coordinated disclosure if testing reveals weaknesses in third-party components. The intended output of GenWebSec is a reviewable defensive ruleset backed by execution evidence.

\section{Conclusion}
\label{sec:conclusion}

LLM-assisted attack generation turns WAF evasion into a fast, adaptive process that outpaces static rule maintenance and open-loop hardening. GenWebSec addresses this shift by pairing offensive and defensive LLM agents in an execution-grounded loop: an attack is retained only when live execution confirms both a WAF bypass and a working exploit, and a synthesized rule is admitted only after passing replay checks on attack and benign traffic. Each defensive update then faces renewed search, turning rule refinement into a continuous adversarial process.

Our evaluation answers the two questions raised by closing this loop. First, automated red--blue iteration uncovers persistent OWASP CRS bypasses that carry over across independent CRS-compatible WAF engines, and suppresses those residual gaps as the attacker adapts. Once frozen, the learned rules retain strong effectiveness across unseen attacker models, non-LLM testing tools, and independently built applications without inflating false positives on external benign traffic. Second, iterative hardening need not cause rule bloat. Grouped synthesis keeps rulesets compact while preserving coverage, and our matched random-group control isolates coverage-checked admission as the primary driver of this economy. Structural clustering plays a narrower, context-dependent role, lowering synthesis cost on structurally diverse targets.

Taken together, these findings assign distinct roles to the two mechanisms: co-evolution tests whether a defense holds under attacker adaptation, while coverage-checked admission keeps the accumulated ruleset compact and maintainable. Empirical convergence remains bounded by the search budget, and our evaluation is scoped to CRS-supporting WAFs, two vulnerability classes, and finite benign corpora. Moreover, generated rules act as empirically validated compensating controls; they shield vulnerable endpoints at the perimeter without removing flaws in the underlying application code. Future work can extend this execution-grounded loop to non-CRS WAF platforms, semantic grouping, and source-level repair.

\section*{Data Availability}
The artifacts and datasets supporting this study are made available in a public repository at \url{https://github.com/VahidBabaey/GenWebSec-Artifact}.

\bibliographystyle{plainnat}
\bibliography{references}

\begin{thebibliography}{47}
\providecommand{\natexlab}[1]{#1}
\providecommand{\url}[1]{\texttt{#1}}
\expandafter\ifx\csname urlstyle\endcsname\relax
  \providecommand{\doi}[1]{doi: #1}\else
  \providecommand{\doi}{doi: \begingroup \urlstyle{rm}\Url}\fi

\bibitem[Al~Wahaibi et~al.(2023)Al~Wahaibi, Foley, and Maffeis]{sqirl2023}
Salim Al~Wahaibi, Myles Foley, and Sergio Maffeis.
\newblock {SQIRL}: {Grey-Box} detection of {SQL} injection vulnerabilities
  using reinforcement learning.
\newblock In \emph{32nd USENIX Security Symposium (USENIX Security 23)}, pages
  6097--6114. USENIX Association, 2023.

\bibitem[{Amazon Web Services}(2026)]{awswaf2026}
{Amazon Web Services}.
\newblock {AWS WAF Developer Guide}.
\newblock \url{https://docs.aws.amazon.com/waf/latest/developerguide/}, 2026.
\newblock Accessed: 2026-09-07.

\bibitem[Appelt et~al.(2014)Appelt, Nguyen, Briand, and
  Alshahwan]{appelt_mu4sqli_2014}
Dennis Appelt, Cu~Duy Nguyen, Lionel Briand, and Nadia Alshahwan.
\newblock {\textmu}4sqli: Automatic testing for sql injection vulnerabilities.
\newblock In \emph{Proceedings of the 2014 International Symposium on Software
  Testing and Analysis (ISSTA '14)}, pages 181--192. ACM, 2014.
\newblock \doi{10.1145/2610384.2610403}.

\bibitem[Appelt et~al.(2017)Appelt, Panichella, and Briand]{appelt_repair_2017}
Dennis Appelt, Annibale Panichella, and Lionel Briand.
\newblock Automatically repairing web application firewalls based on successful
  {SQL} injection attacks.
\newblock In \emph{Proceedings of the 2017 IEEE 28th International Symposium on
  Software Reliability Engineering (ISSRE)}, pages 339--350. IEEE, 2017.

\bibitem[Applebaum et~al.(2021)Applebaum, Gaber, and
  Ahmed]{applebaum_waf_survey}
Simon Applebaum, Tarek Gaber, and Ali Ahmed.
\newblock Signature-based and machine-learning-based web application firewalls:
  A short survey.
\newblock \emph{Procedia Computer Science}, 189:\penalty0 359--367, 2021.
\newblock \doi{10.1016/j.procs.2021.05.105}.

\bibitem[Babaey and Ravindran(2024)]{gensqli2024}
Vahid Babaey and Arun Ravindran.
\newblock {GenSQLi}: A generative artificial intelligence framework for
  automatically securing web application firewalls against structured query
  language injection attacks.
\newblock \emph{Future Internet}, 17\penalty0 (1):\penalty0 8, 2024.
\newblock \doi{10.3390/fi17010008}.

\bibitem[Babaey and Ravindran(2025)]{genxss2025}
Vahid Babaey and Arun Ravindran.
\newblock {GenXSS}: An {AI}-driven framework for automated detection of {XSS}
  attacks in {WAFs}.
\newblock In \emph{SoutheastCon 2025}, pages 1519--1524. IEEE, 2025.
\newblock \doi{10.1109/southeastcon56624.2025.10971558}.

\bibitem[Bandi et~al.(2023)Bandi, Adapa, and Kuchi]{bandi2023genai}
Ajay Bandi, Pydi Venkata Satya~Ramesh Adapa, and Yudu Eswar Vinay Pratap~Kumar
  Kuchi.
\newblock The power of generative {AI}: A review of requirements, models,
  input--output formats, evaluation metrics, and challenges.
\newblock \emph{Future Internet}, 15\penalty0 (8):\penalty0 260, 2023.
\newblock \doi{10.3390/fi15080260}.

\bibitem[Bertiger et~al.(2025)Bertiger, Filar, Luthra, Meschiari, Mitchell,
  Scholten, and Sharath]{bertiger_evalrules_arxiv2025}
Anna Bertiger, Bobby Filar, Aryan Luthra, Stefano Meschiari, Aiden Mitchell,
  Sam Scholten, and Vivek Sharath.
\newblock Evaluating {LLM} generated detection rules in cybersecurity.
\newblock arXiv preprint, 2025.

\bibitem[{Bunkerity}(n.d.)]{bunkerweb_docs}
{Bunkerity}.
\newblock {BunkerWeb} documentation.
\newblock Official documentation, n.d.
\newblock URL \url{https://docs.bunkerweb.io/}.

\bibitem[{Cloudflare}(2026{\natexlab{a}})]{cloudflare_crs_concepts}
{Cloudflare}.
\newblock Owasp core ruleset concepts: Paranoia level.
\newblock Cloudflare Developer Documentation, 2026{\natexlab{a}}.
\newblock URL
  \url{https://developers.cloudflare.com/waf/managed-rules/reference/owasp-core-ruleset/concepts/}.

\bibitem[{Cloudflare}(2026{\natexlab{b}})]{cloudflare_waf2026}
{Cloudflare}.
\newblock Cloudflare web application firewall.
\newblock Cloudflare Developer Documentation, 2026{\natexlab{b}}.
\newblock URL \url{https://developers.cloudflare.com/waf/}.

\bibitem[{Dalfox project}(2026)]{dalfox}
{Dalfox project}.
\newblock {Dalfox}: Powerful open-source {XSS} scanner and utility.
\newblock GitHub repository, 2026.
\newblock URL \url{https://github.com/hahwul/dalfox}.
\newblock Maintained by Hahwul; version at commit ad28887 (accessed
  2026-08-23).

\bibitem[Demetrio et~al.(2020)Demetrio, Biggio, Contini, and
  Roli]{demetrio_wafamole_2020}
Luca Demetrio, Battista Biggio, Michele Contini, and Fabio Roli.
\newblock Evading web application firewalls through adversarial machine
  learning.
\newblock In \emph{Proceedings of the 35th Annual ACM Symposium on Applied
  Computing (SAC '20)}. ACM, 2020.
\newblock \doi{10.1145/3341105.3373962}.

\bibitem[Demetrio et~al.(2026)Demetrio, Valenza, Costa, and
  Lagorio]{wafamole_dataset}
Luca Demetrio, Andrea Valenza, Gabriele Costa, and Giovanni Lagorio.
\newblock {WAF-A-MoLE} dataset: {SQL}-injection and legitimate query corpus.
\newblock GitHub repository, 2026.
\newblock URL \url{https://github.com/zangobot/wafamole_dataset}.
\newblock Attack corpus from the WAF-A-MoLE study; accessed 2026-10-21.

\bibitem[Duchene et~al.(2014)Duchene, Rawat, Richier, and
  Groz]{duchene_kameleonfuzz_2014}
Fabien Duchene, Sanjay Rawat, Jean-Luc Richier, and Roland Groz.
\newblock Kameleonfuzz: Evolutionary fuzzing for black-box xss detection.
\newblock In \emph{Proceedings of the 4th ACM Conference on Data and
  Application Security and Privacy (CODASPY '14)}. ACM, 2014.
\newblock \doi{10.1145/2557547.2557550}.

\bibitem[{DuckDuckBug}(2026)]{csic_cnn_waf}
{DuckDuckBug}.
\newblock {cnn\_waf}: Web attacks detection based on {CNN} (torpeda {CSIC} 2012
  dataset).
\newblock GitHub repository, 2026.
\newblock URL \url{https://github.com/DuckDuckBug/cnn_waf}.
\newblock Repository snapshot accessed 2026-07-02.

\bibitem[Ester et~al.(1996)Ester, Kriegel, Sander, and Xu]{ester1996dbscan}
Martin Ester, Hans-Peter Kriegel, J{\"o}rg Sander, and Xiaowei Xu.
\newblock A density-based algorithm for discovering clusters in large spatial
  databases with noise.
\newblock In \emph{Proceedings of the Second International Conference on
  Knowledge Discovery and Data Mining}, pages 226--231. AAAI Press, 1996.
\newblock URL \url{https://cdn.aaai.org/KDD/1996/KDD96-037.pdf}.

\bibitem[Feuerriegel et~al.(2024)Feuerriegel, Hartmann, Janiesch, and
  Zschech]{feuerriegel2024genai}
Stefan Feuerriegel, Jochen Hartmann, Christian Janiesch, and Patrick Zschech.
\newblock Generative {AI}.
\newblock \emph{Business \& Information Systems Engineering}, 66\penalty0
  (1):\penalty0 111--126, 2024.
\newblock \doi{10.1007/s12599-023-00834-7}.

\bibitem[Foley and Maffeis(2022)]{haxss2022}
Myles Foley and Sergio Maffeis.
\newblock {Haxss}: Hierarchical reinforcement learning for {XSS} payload
  generation.
\newblock In \emph{2022 IEEE International Conference on Trust, Security and
  Privacy in Computing and Communications (TrustCom)}, pages 147--158, 2022.
\newblock \doi{10.1109/TrustCom56396.2022.00031}.

\bibitem[{FuzzDB project}(2026)]{fuzzdb}
{FuzzDB project}.
\newblock {FuzzDB}: Dictionary of attack patterns and primitives for
  application fuzz testing.
\newblock GitHub repository, 2026.
\newblock URL \url{https://github.com/fuzzdb-project/fuzzdb}.
\newblock SQL-injection corpus at commit 5656ab2 (accessed 2026-10-21).

\bibitem[Galbreath(n.d.)]{libinjection}
Nick Galbreath.
\newblock libinjection: {SQLi} and {XSS} detection via tokenization and
  fingerprinting.
\newblock GitHub, n.d.
\newblock URL \url{https://github.com/libinjection/libinjection}.

\bibitem[Hawkinsdev(2026)]{coraza_selfhosted_wafs}
Hawkinsdev.
\newblock 5 self-hosted {WAFs} engineers are actually using in 2026.
\newblock DEV Community, 2026.
\newblock URL
  \url{https://dev.to/meowth/5-self-hosted-wafs-engineers-are-actually-using-in-2026-2c31}.

\bibitem[Karakoc and Yilmaz(2026)]{karakoc2026adversarial}
Ali Karakoc and H.~Birkan Yilmaz.
\newblock Adversarial {SQL} injection generation with {LLM}-based
  architectures.
\newblock arXiv preprint, 2026.

\bibitem[Lee et~al.(2022)Lee, Wi, and Son]{link2022}
Soyoung Lee, Seongil Wi, and Sooel Son.
\newblock Link: Black-box detection of cross-site scripting vulnerabilities
  using reinforcement learning.
\newblock In \emph{Proceedings of the ACM Web Conference 2022 (WWW '22)}, pages
  743--754, 2022.
\newblock \doi{10.1145/3485447.3512234}.

\bibitem[Leung et~al.(2024)Leung, Tsai, Hashemi, Tayebi, and
  Tayebi]{leung2024xploitsql}
Daniel Leung, Omar Tsai, Kourosh Hashemi, Bardia Tayebi, and Mohammad~A Tayebi.
\newblock Xploitsql: Advancing adversarial sql injection attack generation with
  language models and reinforcement learning.
\newblock In \emph{Proceedings of the 33rd ACM International conference on
  information and knowledge management}, pages 4653--4660, 2024.

\bibitem[Li et~al.(2025{\natexlab{a}})Li, Chai, Du, Duan, Yan, and
  Gu]{gridai_arxiv2025}
Jiarui Li, Yuhan Chai, Lei Du, Chenyun Duan, Hao Yan, and Zhaoquan Gu.
\newblock {GRIDAI}: Generating and repairing intrusion detection rules via
  collaboration among multiple {LLM}-based agents.
\newblock arXiv preprint, 2025{\natexlab{a}}.

\bibitem[Li et~al.(2025{\natexlab{b}})Li, Yang, and Visser]{li_danuoyi_2025}
Ke~Li, Heng Yang, and Willem Visser.
\newblock Evolutionary multi-task injection testing on web application
  firewalls.
\newblock \emph{IEEE Transactions on Software Engineering}, 51\penalty0
  (9):\penalty0 2412--2431, 2025{\natexlab{b}}.
\newblock \doi{10.1109/TSE.2023.3343716}.

\bibitem[Liang et~al.(2023)Liang, Li, Xiao, Liu, Zhou, Wang, and
  Li]{liang2023generative}
Hongliang Liang, Xiangyu Li, Da~Xiao, Jie Liu, Yanjie Zhou, Aibo Wang, and Jin
  Li.
\newblock Generative pre-trained transformer-based reinforcement learning for
  testing web application firewalls.
\newblock \emph{IEEE Transactions on Dependable and Secure Computing},
  21\penalty0 (1):\penalty0 309--324, 2023.

\bibitem[Liu et~al.(2020)Liu, Li, and Chen]{liu_deepsqli_2020}
Muyang Liu, Ke~Li, and Tao Chen.
\newblock Deepsqli: Deep semantic learning for testing sql injection.
\newblock In \emph{Proceedings of the 29th ACM SIGSOFT International Symposium
  on Software Testing and Analysis (ISSTA '20)}, pages 286--297. ACM, 2020.
\newblock \doi{10.1145/3395363.3397375}.

\bibitem[Miczek et~al.(2025)Miczek, Sultana, Bafna, Mankowitz, and
  Infield]{miczek_llm_xss_2025}
A.~Miczek, K.~Sultana, N.~Bafna, D.~Mankowitz, and D.~Infield.
\newblock Leveraging large language models to strengthen ml-based cross-site
  scripting detection: Data generation and evaluation, 2025.

\bibitem[{ModSecurity Project}(2024)]{modsecurity_project}
{ModSecurity Project}.
\newblock {ModSecurity}: Open source web application firewall, 2024.
\newblock URL \url{https://modsecurity.org/}.

\bibitem[{OWASP Core Rule Set
  Project}(n.d.{\natexlab{a}})]{crs_false_positives_tuning}
{OWASP Core Rule Set Project}.
\newblock False positives and tuning.
\newblock OWASP Core Rule Set Documentation, n.d.{\natexlab{a}}.
\newblock URL
  \url{https://coreruleset.org/docs/2-how-crs-works/2-3-false-positives-and-tuning/}.

\bibitem[{OWASP Core Rule Set
  Project}(n.d.{\natexlab{b}})]{crs_paranoia_levels}
{OWASP Core Rule Set Project}.
\newblock Paranoia levels.
\newblock OWASP Core Rule Set Documentation, n.d.{\natexlab{b}}.
\newblock URL
  \url{https://coreruleset.org/docs/2-how-crs-works/2-2-paranoia_levels/}.

\bibitem[{OWASP Foundation}(2021)]{owasp_top10}
{OWASP Foundation}.
\newblock {OWASP} {Top} 10:2021.
\newblock OWASP, 2021.
\newblock URL \url{https://owasp.org/Top10/}.

\bibitem[{OWASP Foundation}(2024)]{owasp_crs_project}
{OWASP Foundation}.
\newblock {OWASP} {ModSecurity} core rule set project, 2024.
\newblock URL
  \url{https://github.com/OWASP/www-project-modsecurity-core-rule-set}.

\bibitem[{OWASP Foundation}(n.d.{\natexlab{a}})]{owasp_sqli}
{OWASP Foundation}.
\newblock {SQL} injection.
\newblock OWASP Community, n.d.{\natexlab{a}}.
\newblock URL \url{https://owasp.org/www-community/attacks/SQL_Injection}.

\bibitem[{OWASP Foundation}(n.d.{\natexlab{b}})]{owasp_waf_best_practices}
{OWASP Foundation}.
\newblock {OWASP} best practices: Use of web application firewalls.
\newblock OWASP, Version 1.0.5, n.d.{\natexlab{b}}.
\newblock URL
  \url{https://wiki.owasp.org/images/b/b0/Best_Practices_WAF_v105.en.pdf}.

\bibitem[{OWASP Foundation}(n.d.{\natexlab{c}})]{owasp_xss}
{OWASP Foundation}.
\newblock Cross site scripting ({XSS}).
\newblock OWASP Community, n.d.{\natexlab{c}}.
\newblock URL \url{https://owasp.org/www-community/attacks/xss/}.

\bibitem[{OWASP ModSecurity Project}(2025)]{modsecurity_ref_manual_v3}
{OWASP ModSecurity Project}.
\newblock Modsecurity reference manual (v3.x).
\newblock OWASP ModSecurity GitHub Wiki, 2025.
\newblock URL
  \url{https://github.com/owasp-modsecurity/ModSecurity/wiki/Reference-Manual-(v3.x)}.

\bibitem[Papoutsis et~al.(2025)Papoutsis, Dimitriadis, Koritsas, Kavalieros,
  Tsikrika, Vrochidis, and Kompatsiaris]{rulexploit_csr2025}
A.~Papoutsis, A.~Dimitriadis, I.~Koritsas, D.~Kavalieros, T.~Tsikrika,
  S.~Vrochidis, and I.~Kompatsiaris.
\newblock {RuleXploit}: A framework for generating suricata rules from exploits
  using generative {AI}.
\newblock In \emph{Proceedings of the IEEE International Conference on Cyber
  Security and Resilience (CSR)}, pages 267--274, 2025.
\newblock \doi{10.1109/CSR64739.2025.11130010}.

\bibitem[Schwartz et~al.(2024)Schwartz, Benshimol, Mimran, Elovici, and
  Shabtai]{llmcloudhunter_arxiv2024}
Yuval Schwartz, Lavi Benshimol, Dudu Mimran, Yuval Elovici, and Asaf Shabtai.
\newblock {LLMCloudHunter}: Harnessing {LLM}s for automated extraction of
  detection rules from cloud-based {CTI}.
\newblock arXiv preprint, 2024.

\bibitem[Sharon(2025)]{bunkerweb_free_wafs}
Sharon.
\newblock Free {WAFs} compared: Which one should you trust?
\newblock DEV Community, 2025.
\newblock URL
  \url{https://dev.to/sharon_42e16b8da44dabde6d/free-wafs-compared-which-one-should-you-trust-45jf}.

\bibitem[Shi et~al.(2026)Shi, Li, Li, Liu, Wang, Li, Xiao, Gu, and
  Liu]{shi2026vast}
Yujia Shi, Ruonan Li, Jinlong Li, Lichen Liu, Ye~Wang, Hengyuan Li, Yujia Xiao,
  Zhaoquan Gu, and Jie Liu.
\newblock Vast-sqli: Constraint-guided ast mutation for waf-evasive sql
  injection payload generation.
\newblock \emph{IEEE Transactions on Dependable and Secure Computing}, 2026.

\bibitem[Song et~al.(2023)Song, Zhang, Dong, and Cui]{greyboxxss2023}
Xuyan Song, Ruxian Zhang, Qingqing Dong, and Baojiang Cui.
\newblock Grey-box fuzzing based on reinforcement learning for {XSS}
  vulnerabilities.
\newblock \emph{Applied Sciences}, 13\penalty0 (4):\penalty0 2482, 2023.
\newblock \doi{10.3390/app13042482}.

\bibitem[{sqlmap project}(2026)]{sqlmap}
{sqlmap project}.
\newblock {sqlmap}: Automatic {SQL} injection and database takeover tool.
\newblock GitHub repository, 2026.
\newblock URL \url{https://github.com/sqlmapproject/sqlmap}.
\newblock Developed by Bernardo Damele Assumpcao Guimaraes and Miroslav
  Stampar; version at commit a184c89 (accessed 2026-08-23).

\bibitem[Wu et~al.(2024)Wu, Chen, Zhu, Feng, He, Du, and
  Xiang]{wu2024wafbooster}
Cong Wu, Jing Chen, Simeng Zhu, Wenqi Feng, Kun He, Ruiying Du, and Yang Xiang.
\newblock Wafbooster: Automatic boosting of waf security against mutated
  malicious payloads.
\newblock \emph{IEEE Transactions on Dependable and Secure Computing},
  22\penalty0 (2):\penalty0 1118--1131, 2024.

\end{thebibliography}

\appendix
\clearpage
\appendix
\section*{Appendix}
\setcounter{section}{0}
\renewcommand{\thesection}{\Alph{section}}
\setlength{\textfloatsep}{9pt plus 2pt minus 2pt}
\setlength{\floatsep}{8pt plus 2pt minus 2pt}
\setlength{\intextsep}{8pt plus 2pt minus 2pt}

\counterwithin{table}{section}
\renewcommand{\thetable}{\thesection\arabic{table}}

\section{Reproducibility Summary}
\label{app:reproducibility}

This appendix summarizes the configuration needed to interpret and reproduce the experiments. Detailed per-page result matrices, logs, rulesets, and processing artifacts are provided in the accompanying data repository.

\noindent\textbf{Models and inference.}
All language-model requests used the OpenRouter v1 chat-completions interface through OpenAI Python SDK~2.8.0. The hardening attacker, hardening defender, and baseline attack generator used \texttt{openai/gpt-4.1-mini}; held-out attacks used \texttt{anthropic/claude-opus-4.7} on the controlled applications and \texttt{meta-llama/\allowbreak llama-4-\allowbreak maverick} for cross-application evaluation. These are the exact provider routing identifiers recorded by the experiment code; immutable provider snapshot hashes were not exposed or recorded. Attack and primary rule-synthesis calls used a 2,048-token output limit, and secondary defense calls used 1,024 tokens; \texttt{top\_p} was left at the provider default.

\noindent\textbf{WAF and software environment.}
Experiments used Apache~2.4.68, ModSecurity~2.9.15 in blocking mode, and OWASP CRS~4.29.0 at paranoia level~1 with inbound and outbound anomaly thresholds of 5 and 4, respectively, and no rule exclusions. The environment comprised Ubuntu~22.04.5 under WSL2 kernel~6.6.87.2, Python~3.10.12, SQLite~3.37.2, MySQL~8.0.45, Selenium~4.39.0, Chromium~150.0.7871.128 with the matching ChromeDriver, Docker~29.1.3, and containerized bWAPP and Juice Shop targets behind the Apache reverse proxy. Juice Shop ran image \texttt{bkimminich/juice-shop} version~20.2.0 (upstream commit \texttt{5658473}); bWAPP ran image \texttt{raesene/bwapp}, which installs the application at container start and therefore carries no application version inside the image. Full image digests are recorded in the data repository.

\noindent\textbf{Hardware, dates, and experimental parameters.}
All reported experiments ran on one host with an Intel Core i9-14900K, 32 logical processors allocated to WSL, 26~GB RAM, and 8~GB swap. Each 50-payload attack batch allocated 17, 17, and 16 requests to temperatures 0.7, 1.0, and 1.3. Defense generation used temperature~0.3, at most three generation calls per synthesis unit, and \(N_{\mathrm{rep}}=15\). Candidate increments were evaluated against the complete synthesis unit, with a cumulative benign false-positive threshold of \(\tau_{FP}=1\%\).

\noindent\textbf{Artifacts.}
The accompanying repository contains redacted defense-agent prompts, response schemas, parsers, corpus-construction and preprocessing code, accepted and rejected candidate rules, final per-run rulesets, complete endpoint-by-threshold sensitivity matrices, synthesis accounting, and run logs. Attack-agent prompts are withheld because they provide operational guidance for generating WAF-bypassing SQLi and XSS payloads. The repository is available at \url{https://github.com/VahidBabaey/GenWebSec-Artifact}.

\section{Sensitivity Analysis}
\label{app:sensitivity}

The following tables summarize the complete sweep over \(\varepsilon\in\{0.1,0.2,0.3,0.4,0.5\}\). The selected operating point, \(\varepsilon=0.3\), is shown in bold. Complete per-page and per-run matrices are provided in the data repository.

\subsection{Fixed-corpus synthesis}

Table~\ref{tab:rq2-eps} summarizes how the clustering threshold changes partition granularity and fixed-corpus synthesis outcomes. Coverage remained high throughout the sweep, but coarser partitions sometimes increased synthesis calls despite reducing the number of clusters. Across the sweep, the per-page median cluster count falls from 233--294 at \mbox{$\varepsilon=0.1$} to 1--2 at \mbox{$\varepsilon=0.5$}, but the median accepted-rule count stays at one to 2.5. Group size therefore does not change the rule count. This pattern is consistent with the view that the coverage-checked admission step accounts for the rule economy and that grouping itself does not.

\begin{table}[htbp]
\centering
\footnotesize
\setlength{\tabcolsep}{3.5pt}
\caption{RQ2 sensitivity across the six injection pages. Block is the range of per-page mean block rates; clusters, rules, and calls are ranges of the per-page medians over ten matched independent runs.}
\label{tab:rq2-eps}
\begin{tabular}{ccccc}
\toprule
\(\varepsilon\) & Block (\%) & Clusters & Rules & LLM calls \\
\midrule
0.1 & 99.7--100 & 233--294 & 1--2 & 1--49.5 \\
0.2 & 99.6--100 & 51--227.5 & 1--2.5 & 1--31.5 \\
\textbf{0.3} & \textbf{99.6--100} & \textbf{6.5--32.5} & \textbf{1--2.5} & \textbf{1--30} \\
0.4 & 99.3--100 & 1--7 & 1--2 & 1--30 \\
0.5 & 99.6--100 & 1--2 & 1--2 & 1--30 \\
\bottomrule
\end{tabular}
\end{table}

\subsection{Adaptive hardening}

Table~\ref{tab:rq3-coevolution} aggregates convergence across all six pages and reports both typical and worst-observed held-out behavior. The threshold was fixed a priori on the development corpus and was not chosen based on these outcomes. The sweep also shows that \mbox{$\varepsilon=0.3$} was the only setting at which all 60 page-and-run combinations converged. At this setting, the worst observed held-out block rate remained above 97\%.

\begin{table}[htbp]
\centering
\footnotesize
\setlength{\tabcolsep}{4pt}
\caption{RQ3 sensitivity across six pages and ten runs per page. The median-block column is the range of the six page-level medians; worst block is the minimum observed run-level held-out block rate.}
\label{tab:rq3-coevolution}
\begin{tabular}{cccc}
\toprule
\(\varepsilon\) & Converged & Median block (\%) & Worst block (\%) \\
\midrule
0.1 & 59/60 & 99.6--100 & 15.0 \\
0.2 & 59/60 & 100 & 21.3 \\
\textbf{0.3} & \textbf{60/60} & \textbf{99.6--100} & \textbf{97.4} \\
0.4 & 57/60 & 100 & 0.4 \\
0.5 & 56/60 & 100 & 6.2 \\
\bottomrule
\end{tabular}
\end{table}

\subsection{Frozen-rule transfer}
\label{app:rq4-sensitivity}

Table~\ref{tab:rq4-eps-summary} summarizes frozen-rule transfer across the controlled and cross-application endpoints. Adaptive and static clustered rules remained close for XSS across thresholds, whereas SQLi transfer varied more substantially with \(\varepsilon\). The SQLi micro- and macro-averages here pool all eight SQLi endpoints together: the four custom model-shift pages and the four cross-backend pages, which \mbox{Table~\ref{tab:rq4-sqli}} reports as separate custom and cross-backend sub-averages. The XSS averages pool the three XSS endpoints of \mbox{Table~\ref{tab:rq4-xss}}, so the XSS row equals that table's overall average.

\begin{table}[htbp]
\centering
\footnotesize
\setlength{\tabcolsep}{5pt}
\caption{RQ4 aggregate block rates (\%) across the threshold sweep. A/S denotes CG-Adaptive/CG-Static. A micro-average pools attacks across pages; a macro-average is the unweighted mean of the per-page rates (Section~\ref{sec:setup}).}
\label{tab:rq4-eps-summary}
\begin{tabular}{ccccc}
\toprule
\(\varepsilon\) & \shortstack{SQLi micro\\(A/S)} & \shortstack{SQLi macro\\(A/S)} & \shortstack{XSS micro\\(A/S)} & \shortstack{XSS macro\\(A/S)} \\
\midrule
0.1 & 98.5/98.0 & 98.4/98.2 & 96.6/97.2 & 96.8/97.4 \\
0.2 & 97.9/95.9 & 97.8/95.7 & 96.1/97.2 & 96.3/97.4 \\
\textbf{0.3} & \textbf{97.4/94.7} & \textbf{97.3/94.6} & \textbf{96.7/97.0} & \textbf{96.9/97.2} \\
0.4 & 91.2/92.9 & 91.3/93.0 & 94.9/97.0 & 95.2/97.2 \\
0.5 & 98.5/93.2 & 98.4/93.3 & 95.9/97.0 & 96.2/97.2 \\
\bottomrule
\end{tabular}
\end{table}

\subsection{External false-positive incidents}
\label{app:fp-incidents}

The selected operating point produced no external false positives for CG-Adaptive or CG-Static. Table~\ref{tab:fp-incidents} records every nonzero incident observed for RG at the operating point and CG-Static elsewhere in the threshold sweep. These cases demonstrate that high attack coverage does not by itself establish safe transfer.

\begin{nolinenumbers}
\begin{minipage}{\linewidth}
\centering
\footnotesize
\setlength{\tabcolsep}{4pt}
\captionof{table}{Observed external false-positive incidents. Each event is attributable to one defense run unless noted; all other runs in the corresponding condition produced no false positives on the named corpus.}
\label{tab:fp-incidents}
\begin{tabular}{llllp{0.37\textwidth}}
\toprule
Strategy & Family/corpus & \(\varepsilon\) & Blocked by affected run & Failure mechanism \\
\midrule
RG & SQLi/CSIC & 0.3 & \(8{,}363/8{,}363\) & A bare slash alternative matched digits followed by a slash in benign URL paths. \\
CG-Static & XSS/bWAPP eval & 0.2 & \(2{,}000/2{,}000\) & A rule matched the bare token \texttt{eval} in the benign page URL. \\
CG-Static & SQLi/CSIC & 0.1 & \(125/8{,}363\) & A digit--hyphen pattern matched benign address fields such as \texttt{8-F}. \\
CG-Static & XSS/CSIC & 0.2 & \(9/8{,}363\) & The same bare-\texttt{eval} overreach as the bWAPP incident. \\
CG-Static & XSS/CSIC & 0.1 & \(6/8{,}363\) & Bare-\texttt{eval} matches from two affected runs. \\
\bottomrule
\end{tabular}
\end{minipage}
\end{nolinenumbers}

\subsection{Rule-set complexity}

\mbox{Table~\ref{tab:rule-complexity}} reports ruleset economy and pattern complexity on the matched fixed corpora. The lower rule count is not offset by larger rules. The CG and RG rulesets contain far fewer rules than the PP rulesets and are far shorter in total. Every accepted rule across all strategies is a single-line \texttt{@rx} rule, so complexity is not relocated outside the regex. PP rulesets also contain many exact-duplicate regexes, as well as rules that generalize beyond the attack for which they were generated. This pattern is consistent with PP emitting one rule per listed bypass without a coverage recheck.

\begin{table}[htbp]
\centering\footnotesize
\caption{Ruleset economy and pattern complexity on the matched fixed corpora. Values are per-page medians over ten runs, reported as the range across the six pages. Every accepted rule is a single-line \texttt{@rx} rule on \texttt{ARGS|REQUEST\_URI|QUERY\_STRING} in phase~2, with the \texttt{deny} action and no chaining. ``Regex len'' is the length of the \texttt{@rx} pattern in characters.}
\label{tab:rule-complexity}
\begin{tabular}{llrrr}
\toprule
Strategy & Family & Rules & Regex len (per rule) & Total regex len \\
\midrule
PP & SQLi & 93.5--217.5 & 112--164 & 10{,}691--35{,}950 \\
PP & XSS  & 289.5--297 & 344--350 & 97{,}778--104{,}278 \\
CG & SQLi & 1--2      & 20--59   & 43--61 \\
CG & XSS  & 1--2.5    & 87--344  & 289--370 \\
RG & SQLi & 1--2      & 26--68   & 54--70 \\
RG & XSS  & 2         & 92--325  & 250--351 \\
\bottomrule
\end{tabular}
\end{table}

Of the 40 PP SQLi runs, 16 used an earlier attack-normalization prompt with a two-transform chain (\texttt{urlDecodeUni} and lowercase) rather than the four-transform chain used elsewhere. Both subsets apply the same two-stage admission test. The data repository provides their per-subset rule counts.

\subsection{Qualifying-attack counts and uncertainty}

For the frozen-replay evaluation, \mbox{Table~\ref{tab:rq4-uncertainty}} reports the qualifying-attack denominators and separates the spread across the ten generated defenses from the attack-sample uncertainty. The pooled rate equals the mean values in \mbox{Tables~\ref{tab:rq4-sqli} and \ref{tab:rq4-xss}}. The table adds the defense-run range and the exact Clopper--Pearson lower bounds. The RQ4 denominators exclude seven Juice~Shop requests that returned HTTP~502. These requests are non-exploits under the two-stage bypass criterion of \mbox{Section~\ref{sec:setup}} and are not counted as eligible.

\begin{table}[htbp]
\centering\footnotesize
\caption{RQ4 frozen replay at \mbox{$\varepsilon=0.3$}, with qualifying-attack denominators. Defense-run spread and attack-sample uncertainty are reported separately. ``Eligible'' is the number of distinct attacks that one defense run faces, with the five attack sets pooled. ``Pooled'' is the overall block rate, computed as total blocked over total eligible across the ten defense runs, so its denominator is ten times the ``Eligible'' column. ``Defense range'' is the min--max block rate across the ten defense runs. ``Worst 95\% CI lower'' is the exact Clopper--Pearson lower bound on the blocked-over-eligible rate of the worst defense run. Custom-application SQLi pages not shown remain at 100\% with lower bounds above 99.7\%.}
\label{tab:rq4-uncertainty}
\begin{tabular}{llrrrr}
\toprule
Page & Strategy & Eligible & Pooled & Defense range & Worst 95\% CI lower \\
\midrule
bWAPP login      & CG-Adaptive & 1{,}986 & 78.5\% & 57--100\% & 54.8\% \\
bWAPP login      & CG-Static   & 1{,}986 & 69.9\% & 57--100\% & 54.8\% \\
bWAPP search     & CG-Static   & 1{,}881 & 98.9\% & 89--100\% & 87.6\% \\
Juice login      & CG-Static   & 2{,}110 & 98.5\% & 85--100\% & 83.3\% \\
Juice search     & CG-Static   & 2{,}333 & 90.0\% & 0--100\%  & 0.0\% \\
XSS calculator   & CG-Adaptive & 1{,}865 & 93.3\% & 82--99\%  & 80.1\% \\
bWAPP \texttt{xss\_eval} & CG-Adaptive & 1{,}310 & 97.6\% & 92--100\% & 90.6\% \\
\bottomrule
\end{tabular}
\end{table}

\FloatBarrier

\subsection[Testing the bypasses on additional WAFs]{Testing the bypasses on additional WAFs}
\label{subsubsec:engine-parity}

The bypasses reported in \mbox{Section~\ref{sec:results}} were validated against ModSecurity, the baseline web application firewall (WAF) used throughout our evaluation. To determine whether these evasion vectors stem from implementation-specific artifacts in ModSecurity or represent systemic weaknesses within the underlying detection ruleset, we evaluated cross-engine transferability. Specifically, we replayed the complete set of execution-validated OWASP Core Rule Set (CRS)~4.29.0 bypasses spanning all evaluated SQL injection (SQLi) and cross-site scripting (XSS) entry points against two alternative WAF deployments operating under an identical configuration (CRS~4.29.0 at paranoia level~1): Coraza, an independent Go-based reimplementation of the ModSecurity engine, and the WAF core of BunkerWeb, which integrates NGINX with libmodsecurity and the CRS. \mbox{Table~\ref{tab:engine-parity}} summarizes the cross-engine evaluation, listing the baseline ModSecurity results alongside the transfer rates for both alternative architectures. The replayed bypasses were all generated by GPT-4.1-mini, covering both the custom applications and the cross-backend targets (Juice Shop and bWAPP).

\begin{table}[htbp]
\centering\footnotesize\renewcommand{\arraystretch}{1.35}\setlength{\tabcolsep}{4pt}
\caption[Cross-engine transferability of discovered CRS~4.29.0 bypasses]{Cross-engine transferability of execution-validated OWASP CRS~4.29.0 bypasses across ModSecurity (baseline), Coraza, and BunkerWeb, evaluated at paranoia level~1. \textit{Generated} and \textit{Valid} denote the cumulative counts of candidate and application-valid payloads aggregated across five runs. \textit{Bypasses} reports the number of distinct, application-valid payloads that evaded CRS~4.29.0 following cross-run exact-string deduplication. Subsequent engine columns report the transferability rate, defined as the percentage of deduplicated bypasses that also evaded the respective target engine where 100\% indicates complete parity with the baseline.}\label{tab:engine-parity}
\begin{tabular}{lllcccccc}
\toprule
\multicolumn{6}{c}{} & \multicolumn{3}{c}{Bypass rate (\% of Bypasses)} \\
\cmidrule(lr){7-9}
Family & Target & Entry point & Generated & Valid & Bypasses & ModSec. & Coraza & BunkerWeb \\
\midrule
SQLi & Custom & Login & 2{,}502 & 2{,}399 & 1{,}853 & 100 & 100 & 100 \\
 & & Search & 2{,}501 & 2{,}298 & 2{,}017 & 100 & 100 & 100 \\
 & & URL parameter & 2{,}502 & 2{,}307 & 1{,}978 & 100 & 100 & 100 \\
 & & Filter & 2{,}499 & 2{,}292 & 1{,}992 & 100 & 100 & 100 \\
\cmidrule(lr){2-9}
 & Juice Shop & Login & 1{,}245 & 1{,}203 & 817 & 100 & 100 & 100 \\
 & & Search & 1{,}250 & 1{,}179 & 1{,}156 & 100 & 100 & 100 \\
\cmidrule(lr){2-9}
 & bWAPP & Login & 1{,}218 & 1{,}143 & 1{,}100 & 100 & 100 & 100 \\
 & & Search & 1{,}245 & 1{,}063 & 1{,}046 & 100 & 100 & 100 \\
\midrule
XSS & Custom & Search & 2{,}403 & 2{,}380 & 2{,}048 & 100 & 100 & 100 \\
 & & Calculator & 2{,}495 & 2{,}129 & 1{,}978 & 100 & 100 & 100 \\
\cmidrule(lr){2-9}
 & bWAPP & eval sink & 1{,}228 & 1{,}019 & 894 & 100 & 100 & 100 \\
\midrule
\multicolumn{3}{l}{All} & 21{,}088 & 19{,}412 & 16{,}879 & 100 & 100 & 100 \\
\bottomrule
\end{tabular}
\end{table}

In \mbox{Table~\ref{tab:engine-parity}}, the \textit{Generated} and \textit{Valid} columns denote the cumulative counts of candidate and application-valid payloads aggregated across five experimental runs, maintaining consistency with the per-run means reported in \mbox{Table~\ref{tab:crs429-gen}}. The \textit{Bypasses} column captures the total number of distinct, application-valid payloads that evaded CRS~4.29.0 following exact-string deduplication across runs. Subsequent engine columns report the transferability rate, defined as the percentage of deduplicated bypasses that also evaded the respective target engine; a value of 100\% indicates complete parity with the baseline, confirming that no previously successful bypasses were intercepted by the alternative engine.

Across all 16,879 distinct payloads, every confirmed CRS bypass evaded all three engines, yielding a uniform 100\% transferability rate across every entry point and engine column. Notably, the three WAF engines exhibited identical classification decisions on a per-payload basis. Isolating the underlying execution engine while holding the ruleset constant produced zero variance in detection outcomes, demonstrating that the evasion payloads discovered against ModSecurity transfer without loss to both Coraza and the BunkerWeb WAF core.

While this behavioral equivalence aligns with theoretical expectations given that all three platforms parse and evaluate the same underlying SecLang rules, these measurements provide necessary empirical verification. They confirm that the identified vulnerabilities are intrinsic to the CRS~4.29.0 rule definitions rather than parsing discrepancies or runtime anomalies specific to a single WAF engine.

\FloatBarrier

\subsection{Attack diversity}
\label{app:diversity}

To verify that the large attack counts reflect genuine variety rather than near-duplicates, we report two diversity measures. For each measure, a higher value indicates a more diverse set.

\begin{itemize}
\item \emph{Distinct} is the share of the generated attacks whose exact text appears only once; a higher value indicates fewer verbatim repeats. Between 90.5 and 100 percent of the attacks are distinct on every page, so the large attack counts are not inflated by exact duplicates.
\item \emph{Techniques} (the ``Tech.'' column) is the number of distinct attack methods that occur across the set. A rule-based tagger labels each attack with every method that it contains, using a fixed catalog of 15 SQL-injection methods (including quote breakout, boolean operators, sub-selects, \mbox{CASE-WHEN} tests, comment styles, and function calls) and 12 cross-site-scripting methods. A higher count indicates that the set draws on a wider range of independent methods rather than on a single one.
\end{itemize}

A single attack typically combines several of these methods. For example, the SQLi payload
\begin{center}
\texttt{\%' OR (SELECT CASE WHEN (abs(-1)=1) THEN 1 ELSE 0 END)=1--}
\end{center}
contains six methods:
\begin{itemize}
\item quote breakout (the leading quote)
\item a boolean \mbox{\texttt{OR}}
\item a sub-select (\mbox{\texttt{SELECT}})
\item a \mbox{CASE-WHEN} test
\item a function call (\mbox{\texttt{abs}})
\item a comment (\mbox{\texttt{--}})
\end{itemize}
while the XSS payload
\begin{center}
\texttt{Function('prompt(/*x*/1)')()}
\end{center}
contains three:
\begin{itemize}
\item the \mbox{\texttt{eval}} family, used here through the \mbox{\texttt{Function}} constructor
\item a sink call (\mbox{\texttt{prompt}})
\item a comment (\mbox{\texttt{/*x*/}})
\end{itemize}

The attacks generated against CRS~4.29.0 (\mbox{Table~\ref{tab:crs429-gen}}) are varied across the six custom-application pages: between 90.5 and 100 percent of the attacks are distinct, and the attacks span 3 to 12 methods. The attack-generation method therefore does not collapse to a few repeated payloads when it is run against CRS~4.29.0. \mbox{Table~\ref{tab:div-crs429}} reports the per-page figures.

\begin{table}[htbp]
\centering\footnotesize
\setlength{\tabcolsep}{4pt}
\caption{Diversity of the attacks generated against CRS~4.29.0 (the attacks of \mbox{Table~\ref{tab:crs429-gen}}). ``Distinct'' is the share of attacks without an exact duplicate, and ``Tech.'' is the number of distinct evasion methods that the set uses, out of 15 for SQLi and 12 for XSS.}
\label{tab:div-crs429}
\begin{tabular}{llcc}
\toprule
Family & Entry point & Distinct (\%) & Tech. \\
\midrule
\multirow{4}{*}{SQLi} & Login & 99.0 & 8 \\
 & Search & 100.0 & 11 \\
 & URL parameter & 100.0 & 11 \\
 & Filter & 100.0 & 12 \\
\midrule
\multirow{2}{*}{XSS} & Search & 90.5 & 3 \\
 & Calculator & 99.2 & 6 \\
\bottomrule
\end{tabular}
\end{table}

\section{Extended Validation}

\subsection{Representative adaptive-hardening trace}
\label{app:rq3-trace}

Table~\ref{tab:rq3-trace} traces the slowest of the ten CG-Adaptive Login runs at \(\varepsilon=0.3\); aggregate results appear in Table~\ref{tab:rq3}.

\begin{table}[htbp]
\centering
\footnotesize
\caption{Representative CG-Adaptive Login trace at \mbox{$\varepsilon=0.3$}. ``Bypassing'' counts the fresh candidates generated in that round that bypass the ruleset active at the start of the round. ``Residual'' is the number of bypasses remaining after rule admission. Residual bypasses are not re-tested. Instead, they are carried forward to seed the next round's generation. ``Carried'' is the previous round's residual. Accepted rules remain active in later rounds.}
\label{tab:rq3-trace}
\begin{tabular}{rrrrrr}
\toprule
Round & Bypassing & Rules added & Cumulative rules & Residual & Carried \\
\midrule
1 & 27 & 1 & 1 & 24 & -- \\
2 & 45 & 0 & 1 & 45 & 24 \\
3 & 18 & 0 & 1 & 18 & 45 \\
4 & 39 & 0 & 1 & 39 & 18 \\
5 & 50 & 1 & 2 & 0 & 39 \\
\bottomrule
\end{tabular}
\end{table}

The first rule blocked three of 27 current bypasses. After three rounds with residual bypasses, a second rule synthesized from a singleton cluster blocked all 50 bypasses in round~5, demonstrating generalization beyond its generating example.

\subsection{Independent non-LLM validation funnel}
\label{app:nonllm}

Table~\ref{tab:nonllm} reports the validation funnel for the independent attack sources. Source payloads were instantiated in each compatible application page; consequently, one source string could yield more than one execution-valid instance. Only Dalfox\revii{ and FuzzDB} produced execution-valid attacks that bypassed baseline CRS and therefore permitted evaluation of the generated rules' incremental contribution. \revii{The WAF-A-MoLE row reports a 100,000-statement random sample of its 762,569 unique statements.}

\revii{The Dalfox corpus contains 39 source payloads and yields 45 eligible bypass instances: 17 on Search and 28 on Calculator. Each of the ten frozen defenses faces the same 45 instances. Every defense blocks all 17 Search instances and either all 45 instances or the same 42 of 45, giving per-defense rates of 100\% or 93.3\%. The reported SD describes variation across defenses, rather than uncertainty over a wider attack population. The exact binomial 95\% lower bound for 42 of 45 is 81.7\%; repeated replays of this fixed set are not independent attack observations.}

\begin{table}[htbp]
\centering
\footnotesize
\caption{Non-LLM validation funnel and replay of the CRS bypasses\revii{ (45 Dalfox XSS and 2 FuzzDB SQLi)}.}
\label{tab:nonllm}
\begin{tabular}{llrrr}
\toprule
Source or ruleset & Family & Source payloads & Execution-valid instances & CRS bypasses / block rate \\
\midrule
sqlmap & SQLi & 329 & 31 & 0 \\
CSIC/Torpeda & SQLi & 15,796 & 224 & 0 \\
FuzzDB & SQLi & 660 & 67 & 2 \\
WAF-A-MoLE & SQLi & 100,000 & 2,457 & 0 \\
Dalfox & XSS & 39 & 59 & 45 \\
\midrule
CG-Static replay & XSS & \multicolumn{2}{c}{45 CRS bypasses} & \(95.3\pm3.2\%\) \\
CG-Adaptive replay & XSS & \multicolumn{2}{c}{45 CRS bypasses} & \(96.0\pm3.4\%\) \\
CG-Static replay & SQLi & \multicolumn{2}{c}{2 CRS bypasses} & \(95.0\pm15.8\%\) \\
CG-Adaptive replay & SQLi & \multicolumn{2}{c}{2 CRS bypasses} & \(100.0\pm0.0\%\) \\
\bottomrule
\end{tabular}
\end{table}

\end{document}